\documentclass[12pt,letterpaper]{article}

\usepackage[margin=1in]{geometry}

\RequirePackage[OT1]{fontenc}
\usepackage{natbib}
\usepackage{setspace}
\RequirePackage[colorlinks,citecolor=blue,urlcolor=blue]{hyperref}
\usepackage[english]{babel}
\usepackage{amsthm}
\usepackage{amsmath,bigints}
\usepackage{amsfonts}
\usepackage{amssymb}
\usepackage{graphicx,subcaption}
\usepackage{enumerate}
\usepackage{color}
\usepackage{array}
\usepackage{psfrag,epsf}
\usepackage{url} 
\usepackage[export]{adjustbox}
\usepackage{bm,float}
\usepackage{titling}

\def\frac#1#2{{\textstyle{#1\over#2}}}

\DeclareSymbolFont{AMSb}{U}{msb}{m}{n}
\DeclareMathSymbol{\Natural}{\mathbin}{AMSb}{"4E}
\DeclareMathSymbol{\Integer}{\mathbin}{AMSb}{"5A}
\DeclareMathSymbol{\Real}{\mathbin}{AMSb}{"52}
\DeclareMathSymbol{\Rational}{\mathbin}{AMSb}{"51}
\DeclareMathSymbol{\Imaginary}{\mathbin}{AMSb}{"49}
\DeclareMathSymbol{\Complex}{\mathbin}{AMSb}{"43} 
\DeclareMathSymbol{\Disk}{\mathbin}{AMSb}{"44} 
\def\bi{\begin{itemize}}
\def\ei{\end{itemize}}
\def\bd{\begin{description}}
\def\ed{\end{description}}
\def\ben{\begin{enumerate}}
\def\een{\end{enumerate}}
\def\bv{\begin{verbatim}}
\def\ev{\end{verbatim}}

\def\hat#1{{\widehat{#1}}}

\def\2to{{\ {\buildrel 2\over \longrightarrow}\ }}

\def\I1ton{{$I_1,\ldots,I_n$}}
\def\X1ton{{$X_1,\ldots,X_n$}}
\def\Y1ton{{$Y_1,\ldots,Y_n$}}
\def\Z1ton{{$Z_1,\ldots,Z_n$}}
\def\R1ton{{$R_1,\ldots,R_n$}}
\def\e1ton{{$e_1,\ldots,e_n$}}
\def\t1ton{{$t_1,\ldots,t_n$}}
\def\x1ton{{$x_1,\ldots,x_n$}}
\def\y1ton{{$y_1,\ldots,y_n$}}
\def\z1ton{{$z_1,\ldots,z_n$}}

 \def\blindversion{} 

\newcommand{\blind}[2]{%
  \ifdefined\blindversion
    #1
  \else
    #2
  \fi
}

\begin{document}
\doublespacing

\thispagestyle{empty}
\baselineskip=28pt
\vskip 5mm
\begin{center} {\Large{\textbf{Neural Feature Gaussian Processes for Calibrating a Soil Moisture Model}}}
\end{center}


\baselineskip=12pt

\blind{\begin{center}
  \large
  Anis Pakrashi$^{1}$, Murali Haran$^{1}$, Shan Zuidema$^{2}$ \\[1.5em]
  
  \footnotesize
  $^{1}$ Department of Statistics, The Pennsylvania State University, University Park, Pennsylvania 16802, USA. \\
  $^{2}$ Earth Systems Research Center, Institute for the Study of Earth, Oceans, and Space, The University of New Hampshire, Durham, New Hampshire 03824, USA.
\end{center}}



\baselineskip=17pt
\vskip 4mm
\centerline{\today}
\vspace{1mm}

\begin{center}
{\large{\bf Abstract}}
\end{center}
Water balance models (WBMs) are physics-based computer models that simulate high-resolution soil moisture to estimate water availability and evaluate hydrological risks such as floods and droughts. Their utility depends on rigorously calibrating parameters against observations while accounting for uncertainty. However, calibration  poses a severe challenge because WBM outputs are high-dimensional, spatio-temporal, and expensive to simulate. Standard Gaussian process (GP) calibration is intractable for such data, while neural posterior estimation (NPE) struggles with uncertainty quantification and scarce training simulations. To resolve this, we introduce a neural-feature Gaussian process (Nf-GP) framework that bridges the flexibility of NPE with the reliable performance and uncertainty quantification of GP in low-sample settings. Nf-GP utilizes deep neural networks to extract essential low-dimensional features from model outputs and observations, which a GP then uses for emulation and Bayesian calibration. Nf-GP succeeds in simulated scenarios where NPE performs poorly and standard GPs are infeasible. We use Nf-GP to calibrate our soil moisture model, providing inference and insights about two important parameters that impact drought and flood risk. Our approach has broad potential applications in environmental science and other disciplines where model simulations are computationally expensive and outputs are high-dimensional.

\baselineskip=16pt

\vspace{0.5cm}


\pagenumbering{arabic}
\baselineskip=24pt

\newpage

\section{INTRODUCTION}
\label{sec:introduction}

Soil moisture affects agricultural productivity, drought and flood risk, and the exchange of water and energy between land and atmosphere, making its reliable estimation important for environmental assessment and planning. In this manuscript we consider the problem of characterizing current soil moisture conditions and projecting future soil moisture, focusing on a region in the United States. Water balance models  (WBMs) \citep{Grogan2022WBM, batelaan2001wetspass, abdollahi2017distributed} provide a physically based framework for this task by representing the inputs, outputs, and storage of water in the soil. Their use for inference and projection requires careful calibration against observational data and explicit accounting for discrepancies between model output and observations.  This calibration is challenging because --- as is common across many fields, particularly the environmental sciences --- the model produces spatiotemporal output and is computationally expensive to run, allowing only a limited number of simulations. While there is a large body of literature on computer model emulation and calibration, starting with the seminal work of \cite{kennedy2001bayesian}, the  particular statistical problem we consider here is still an open problem.  

Computer models like WBMs are valuable for understanding complex physical processes. An important source of uncertainty in WBMs is due to the fact that key parameters driving the behavior of the models are unknown. Parameter calibration addresses this by using observational data to refine our knowledge of these parameters, representing them as probability distributions where values more consistent with real-world observations are assigned higher probabilities, while accounting for model imperfections and errors in the data.   
 Computer model calibration with multivariate model outputs has been the focus of several previous studies  \citep[cf.][]{higdon2008computer, bhat2010computer, bayarri2007validation,ChangHaran2014}. Because computer models are often computationally expensive, researchers can only run the model for a limited sample of parameter values. Additionally, the resulting output is often high-dimensional and spatially and temporally dependent, requiring a statistical approach that can manage complex fields without sacrificing computational efficiency. This is where emulation becomes an integral part of the calibration process. An emulator is a statistical surrogate of the complex physical process, built upon limited number of available model runs. Emulators help to approximate the model output in locations where the model could not be run. Gaussian process emulators \citep[cf.][]{o1978curve, currin1987bayesian, sacks1989design, kennedy2001bayesian} are very popular as they are flexible and can be trained on limited samples. Because Gaussian processes correspond directly to a statistical model, it is easy to account for various sources of error  and proceed with standard likelihood-based inference; they therefore simplify uncertainty quantification. 

A fundamental challenge with Gaussian processes is their slow computation in high-dimensional settings---a common scenario across physical models in domains like the environmental sciences, astronomy, and cell biology.  \cite{bayarri2007computer} suggest a wavelet-based approach for functional data, while \cite{ChangHaran2014} and \cite{higdon2008computer} describe computationally efficient calibration methods using principal component analysis (PCA) for high-dimensional spatial outputs. Although some extensions address non-Gaussian spatial outputs \citep[cf.][]{chang2016calibrating, Chang2016AOAS, chang2022ice}, extending these approaches to spatio-temporal outputs remains an open problem. 
 
 An exciting new class of methodology that has emerged in the past decade is neural posterior estimation (NPE) \citep{papamakarios2016fast,papamakarios2021normalizing}, which is an important class of algorithms under the umbrella of ``simulation-based inference'' (SBI) \citep[cf.][]{cranmer2020frontier}.  Despite their widespread adoption in astronomy \citep[see][and references therein]{cranmer2020frontier} and growing use in complex epidemiological and environmental applications \citep[cf.][]{zammit2025neural}, these methods perform poorly when computational costs limit us to a small number of model runs, as we later demonstrate.
 

To address the challenges of calibration for a water balance model we propose the neural feature Gaussian process (Nf-GP), a model calibration technique that integrates the representative power of deep learning \citep{hinton2006reducing, rumelhart1986learning} with the reliable performance and uncertainty quantification of GP in low-sample settings. 
By combining the advantages of deep neural networks and Gaussian processes, our method is flexible enough to capture the relationship between model parameters and their high-dimensional output while remaining computationally expedient and allowing for rigorous uncertainty quantification. 
Our approach proves particularly valuable in spatiotemporal settings, where the volume of data often renders traditional calibration methods impractical. We study Nf-GP in the context of a water balance model called \texttt{pyWBM} \citep{lafferty2025combined}, designed to generate high-resolution soil moisture simulations. Because these simulations vary across space and time at a granular scale, the resulting output is high-dimensional. We find that our Nf-GP approach is computationally efficient for model calibration with spatiotemporal data; given how common this calibration problem is across fields like the environmental sciences, engineering, and ecology, Nf-GP may have broad applications across a wide variety of complex physical models. For \texttt{pyWBM}, Nf-GP provides posterior distributions for key soil parameters, helping to better account for parametric uncertainty in soil moisture projections and yielding more realistic estimates of hydrologic flows and crop suitability under future droughts.


The remainder of this manuscript is organized as follows. Section~\ref{sec:wbm} introduces the hydrologic model, detailing its background and the structure of its spatio-temporal projections. It also describes the SMAP dataset used for calibrating \texttt{pyWBM}. Section~\ref{sec:calibframework} outlines the calibration problem and the motivation for our approach. Section~\ref{sec:method} proposes the neural GP framework for the calibration of the soil moisture space-time model, starting with the construction of the emulator and concluding with the Bayesian calibration approach.  Section~\ref{sec:applicationsimulated} discusses the application of our methods to simulated examples. In Section~\ref{sec:applicationSMAP} we explain the results and scientific implications of applying our method to the SMAP dataset.  
Finally, Section~\ref{sec:discussion} provides a summary of our method along with broad potential applications and outlines potential directions for future work. 

\section{SOIL MOISTURE DYNAMICS AND DATA}
\label{sec:wbm}

This section describes the water balance model used to simulate soil moisture and the SMAP dataset we use to calibrate the model.

\subsection{Water Balance Model}
\label{subsec:pywbm}
 
A water balance model (WBM) is a process-based, gridded global hydrologic model designed to simulate the land surface components of the global water cycle \citep{Grogan2022WBM}. Since its initial formulation in \cite{vorosmarty1989continental}, the model has evolved into a comprehensive open-source framework that represents critical land-water dynamics, including snowpack, soil moisture, groundwater,  and runoff \citep{prusevich_decomposing_2025}. A distinguishing feature of the WBM is its integration of direct anthropogenic influences; it accounts for industrial and domestic water demand, agricultural irrigation, and the presence of hydro-infrastructure such as dams, reservoirs, and inter-basin transfers. The model's versatility allows it to operate across a continuum of scales, from localized watersheds to global freshwater systems, while assimilating diverse data streams ranging from glacier melt to econometric land-use models.

\begin{figure}[b!]
  \centering
    \includegraphics[width=0.5\textwidth]{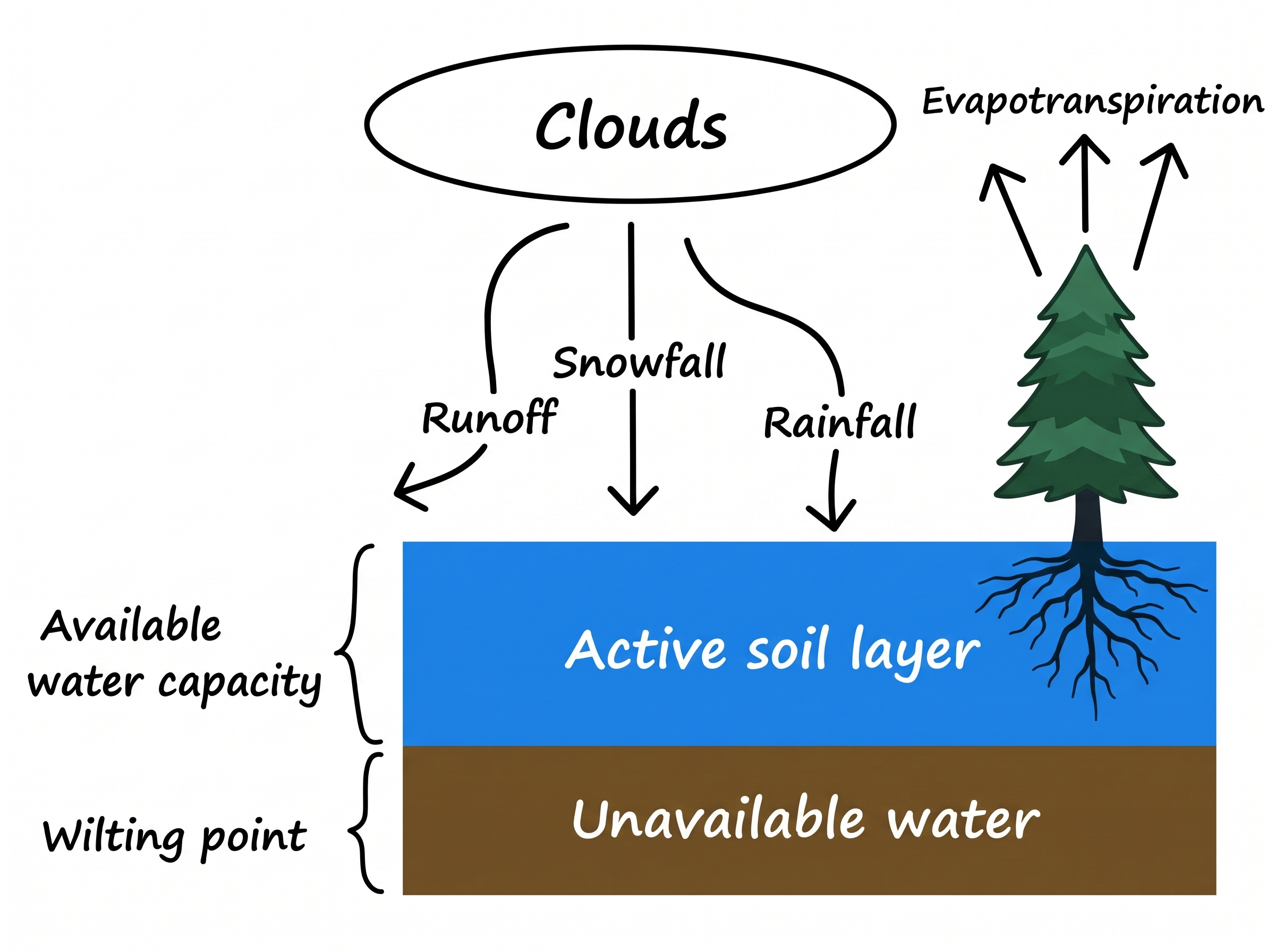}
    \caption{Schematic of soil moisture dynamics in pyWBM. The figure is inspired by \cite{lafferty2025combined}. Water is replenished by precipitation sources and lost due to evapotranspiration. The parameters—available water capacity and wilting point—are associated with their respective soil layers. We used Google AI (Gemini) to finetune this image.}
  \label{fig:schematicpywbm}
\end{figure}

In this study, we utilize \texttt{pyWBM} \citep{lafferty2025combined}, a Python-based implementation specifically focused on the soil moisture submodule of WBM v.1.0.0. This submodule, which serves as the core of \texttt{pyWBM}, employs a conceptual ``bucket model'' approach to calculate temporal changes in soil water content within the root zone. Within the \texttt{pyWBM} framework, the soil column budget is governed by water inputs from precipitation and snowmelt, while the primary drivers of moisture loss are mediated through evapotranspiration processes. A comprehensive list of the parameters governing soil moisture outputs is provided in Table 1 of \cite{lafferty2025combined}. In this research, we focus on two critical parameters: the available water capacity ($W_{cap}$) and the wilting point ($W_{wp}$), hereafter referred to as $\theta_1$ and $\theta_2$, respectively. Both are measured in units of millimeters per meter (mm/m). The available water capacity represents the maximum volume of water within the active soil layer that plant roots can successfully extract for essential biological functions, such as photosynthesis. Conversely, the wilting point defines the threshold at which water is held so tightly by soil particles--due to tension--that it becomes inaccessible to plants, effectively remaining outside the usable portion of the active layer. A diagram that represents the above details is shown in Figure~\ref{fig:schematicpywbm}. Because these parameters dictate the dynamic range of the soil column's moisture content, their accurate calibration is essential for ensuring that simulations remain physically consistent with real-world observations.  These parameters can be specified as spatially explicit or as scalar values representing a homogeneous parameter assumption across the simulation domain. 

\begin{figure}[b!]
  \centering
    \includegraphics[width=1\textwidth]{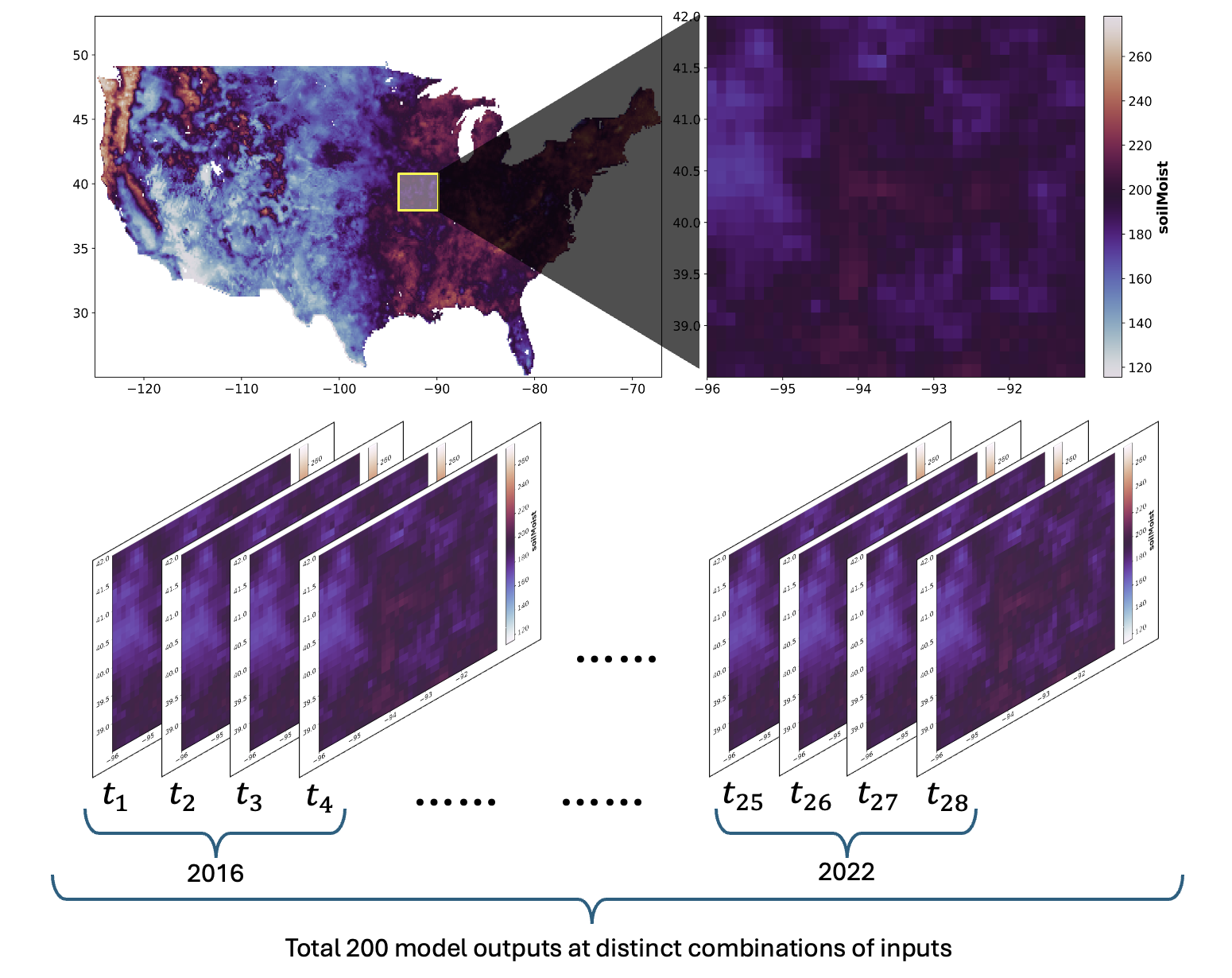}
    \caption{Schematic of the setup used for the calibration problem. The images illustrate a single spatio-temporal model output and our training set comprises 200 such outputs. The first row represents the spatial dimension, covering a region of the US Midwest. The second row gives an idea of the temporal range, spanning all quarters from $2016$ to $2022$.}
  \label{fig:schematicsetup}
\end{figure}

We extract a subset of \texttt{pyWBM} daily soil moisture output from a simulation covering the contiguous United States at a geographic spatial resolution of 5-arcmin (approximately 10 km pixel size) from 1980-2025. We down-select the available spatial and temporal dimensions for tractability.  We aggregate daily soil moisture to quarterly averages to capture seasonal effects and isolate the simulation epoch between 2016 and 2022 resulting in a total of 28 time steps.  Our spatial domain is narrowed to a region in the U.S. Midwest encompassing portions of Iowa, Missouri, Kansas and small parts of Nebraska and Illinois, a region of fairly homogenous landscape properties to minimize variation in factors that could confound our representation of soil moisture variability. Consequently, the final spatial grid consists of 28 latitude and 40 longitude coordinates at a 5-arcminute resolution, resulting in a total output dimension of $28 \times 28 \times 40$. A schematic of this spatio-temporal structure is provided in Figure~\ref{fig:schematicsetup}. In total, we produce 200 model outputs, $Y_1, \dots, Y_{200}$, generated from runs with distinct combinations of parameter values $\{\bm\theta_1,\bm\theta_2,\ldots,\bm\theta_{200}\}$ with each introduced as a homogeneous (scalar) for each simulation.  This collection of outputs forms the basis of our emulation. The simulations take on the order of 5 minutes to run. We ran it 200 times because that is realistically how many times we can run it for the full WBM; we are concerned with developing methodology that will ultimately be useful to calibrate the full and much more computationally expensive WBM. The ability to perform efficient and well-calibrated simulations of soil moisture in this region would be useful for estimating risks to crop failure due to water-logging \citep{CisnerosPineda2026} or the combination of drought and heat \citep{haqiqi2025global}. 

\subsection{Soil Moisture Data}
\label{subsec:SMAP}

\begin{figure}[b!]
  \centering
    \includegraphics[width=0.7\textwidth]{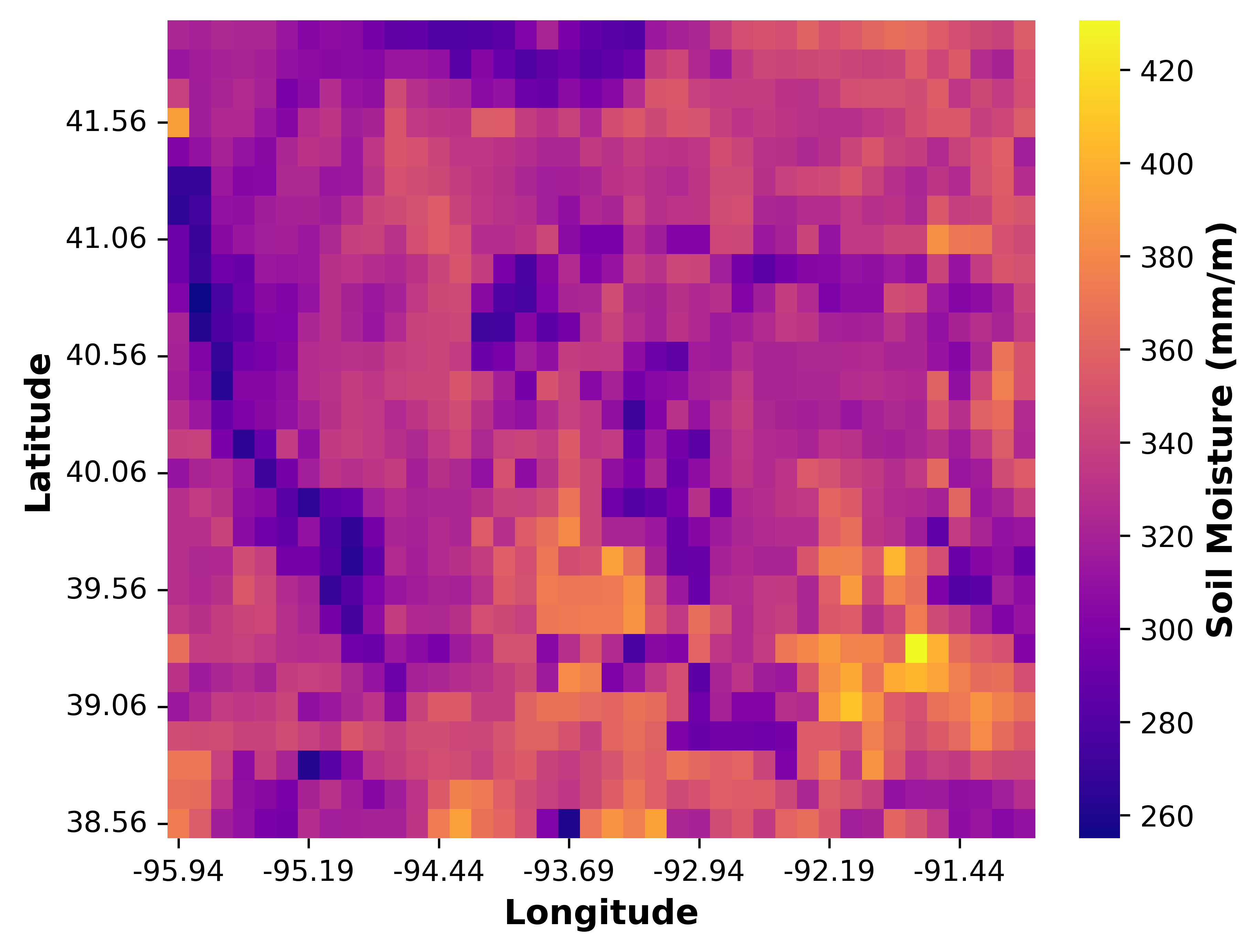}
    \caption{Time-averaged image showing the spatial features of the SMAP dataset used in the calibration problem. The spatio-temporal resolution and expanse is considered similar to the model simualtions as shown in Figure~\ref{fig:schematicsetup}.}
  \label{fig:smap}
\end{figure}

We utilize daily root-zone soil moisture retrievals from the Soil Moisture Active Passive (SMAP) mission, an Earth observation satellite operated by NASA-JPL \citep{entekhabi2010soil, o2010nasa, moran2010fostering}. SMAP employs an L-band passive microwave radiometer to measure the Earth's surface brightness temperature, which is highly sensitive to the soil's dielectric constant and, consequently, its liquid water content. Specifically, the instrument records volumetric soil moisture, which is, the fraction of liquid water volume per unit of soil volume, expressed in units of $\text{m}^3/\text{m}^3$. This satellite observatory provides global mapping of surface soil water content with a 2-to-3-day revisit time. 
Here we obtained Level-4 SMAP products from NASA's EarthData via a proxy at the National Snow and Ice Data Center, deprojected to a geographic coordinate system, and extracted data over our region of interest from latitude 38.5 to 42.0 N and longitude -96.0 to -91.0 for 2016-01-01 to 2022-12-31.  Total soil moisture from pyWBM was compared to the whole rootzone soil moisture variable ``$sm\_rootzone$'' of SMAP, which represents daily relative soil saturation from 0-100 cm depth as inferred through data assimilation via the GEOS-5 Catchment land surface model following \citep{reichle_level_2014}. Figure~\ref{fig:smap} shows the time-averaged spatial field of the dataset.

\subsection{Outline of the Scientific Problem}
\label{subsec:objective}

Accurately simulating soil moisture dynamics is essential for assessing water availability and projecting hydrological extremes such as droughts and floods. However, physics-based hydrological models rely on key soil and land-surface parameters that cannot be easily measured at regional scales and must instead be inferred from observational data. In this study, our objective is to calibrate the physical parameters of \texttt{pyWBM} using the ensemble of model simulations detailed in Section~\ref{subsec:pywbm} and the satellite dataset described in Section~\ref{subsec:SMAP}. 


\section{SOIL MOISTURE MODEL CALIBRATION}
\label{sec:calibframework}

We now outline the statistical challenge and motivate the development of our new method for calibration. Our goal is to calibrate the water balance model parameters against observational data while quantifying uncertainty. We adopt the standard Bayesian calibration framework established by \cite{kennedy2001bayesian}. Under this formulation, the relationship between the physical observations and the computer model is expressed as

\begin{equation}
    \mathbf{Z} = \mathbf{Y(\theta^*)} + \bm{\delta}_\kappa + \bm{\epsilon}_\nu     \label{eq:calib}
\end{equation}

where $\mathbf{Z}$ denotes the empirical observations, $\mathbf{Y(\theta)}$ represents the computer model simulation evaluated at parameter setting $\theta$, and $\theta^*$ is the unknown true parameter vector. The term $\bm\delta_\kappa$ captures the systematic model-data discrepancy parameterized by $\kappa$, while $\bm\epsilon_\nu$ accounts for random measurement error parameterized by $\nu$. Because evaluating a complex physical model $\mathbf{Y(\cdot)}$ directly is computationally prohibitive, the first stage of the framework relies on emulation. Specifically, we replace the expensive simulator $\mathbf{Y(\cdot)}$ with a fast statistical surrogate $\bm{\eta(\cdot)}$ trained on a limited ensemble of model runs, which rewrites Equation~\ref{eq:calib} as
\begin{equation}
    \mathbf{Z} \approx \bm{\eta(\theta^*)} + \bm{\delta}_\kappa + \bm{\epsilon}_\nu.     \label{eq:emulcalib}
\end{equation}
Substituting this emulator into the observation model yields an approximate likelihood function, $\hat{\mathcal{L}}(\theta, \cdot; \mathbf{Z})$, inferred directly from the model simulations. Bayesian calibration then combines this surrogate-based likelihood with prior distributions over the unknown parameters to obtain the joint posterior distribution
\begin{equation}
\pi(\theta, \kappa, \nu \mid \mathbf{Z}) \propto \hat{\mathcal{L}}(\theta, \kappa, \nu; \mathbf{Z}) f(\theta, \kappa, \nu). \label{eq:postcalib}
\end{equation}

Gaussian Processes (GP) have been widely used to analyze large spatial datasets due to their flexibility \citep{nychka2015multiresolution, banerjee2008gaussian}. We employ a framework where the GP governs the emulation phase of the calibration  \citep{kennedy2001bayesian, sacks1989design, santner2003design}. A GP is an infinite-dimensional stochastic process that assigns a random variable to every point in a continuous domain, effectively approximating a complex, computationally expensive function as $f(\boldsymbol{\theta}) \sim \mathcal{GP}(m(\boldsymbol{\theta}), k(\boldsymbol{\theta}, \boldsymbol{\theta}'))$. A fundamental property of the GP is that once the mean function $m(\boldsymbol{\theta})$ and covariance kernel $k(\boldsymbol{\theta}, \boldsymbol{\theta}')$ are specified the distribution of any finite collection of points follows a multivariate normal distribution. Consequently, the GP serves as a valuable surrogate that learns the underlying model behavior from a limited ensemble of simulations ($f_1, \dots, f_n$). This allows for a flexible Bayesian framework that provides rigorous uncertainty quantification by using the GP to provide a closed form approximation to the real computer model, while accounting for emulation uncertainty. 

\subsection{Motivation for Dimension Reduction}
\label{subsec:DR}

The high dimensional spatio-temporal output of \texttt{pyWBM} poses major modeling and computational challenges.  For each of the 200 parameter space samples, the resulting spatio-temporal output has a dimension of $28 \times 28 \times 40$, totaling $N = 31,360$ data points per simulation. Fitting a standard Gaussian Process involves Cholesky decomposition with a computational complexity $\mathcal{O}(N^3)$ which makes a naive use of GPs computationally infeasible.  
PCA-based methods and their extensions suffer from well-known limitations \citep[cf.][]{JolliffeCadima2016} that complicate their implementation and render them inadequate for spatio-temporal model outputs. Attempting to resolve this by specifying a parametric spatio-temporal covariance kernel capable of simultaneously capturing these localized spatial dependencies and complex long-range temporal dynamics remains practically intractable without imposing unrealistic simplifying assumptions, such as separability or stationarity \citep{gneiting2002nonseparable, cressie2015statistics}.

\cite{ChangHaran2014} propose a PCA-based methodology to facilitate model calibration using dimension reduction. However, its application remains challenging in high-dimensional spatio-temporal settings. This approach reduces the dimensionality of the model output space through matrix factorization, allowing a Gaussian Process to operate on a lower-dimensional manifold to assist in emulation and subsequent calibration. While this method proved effective for spatial Gaussian-distributed outputs, its implementation becomes difficult with the addition of a temporal dimension. 
How to construct a computationally efficient dimension-reduction emulation and calibration method capable of preserving the structural integrity of spatio-temporal model outputs in complex, nonlinear regimes remains an open question.  

\subsection{Challenges with Neural Posterior Estimation}
\label{subsec:NPE}

Simulation-based inference (SBI) \citep{papamakarios2016fast, cranmer2020frontier, papamakarios2021normalizing} offers a potentially flexible and computationally expedient approach for model calibration by using the enormous flexibility of deep neural networks. SBI estimates model parameters from observed data when the likelihood function is intractable by generating synthetic data from a forward simulator. Deep neural networks are trained on these simulated parameter–data pairs to directly learn posterior distributions. Neural posterior estimation (NPE) is a specific type of SBI and a very promising approach for calibration when a large number of model simulations are available. However, NPE requires a large training ensemble and hence fails in our scenario (see examples of how it fails in our model in Appendix \textcolor{red}{C}). We find from our study of the application of NPE to simulated cases that it works very poorly with limited numbers of model simulations. The NPE-generated posteriors exhibit poor calibration, placing negligible probability mass near the true parameter values (see Figure \textcolor{red}{1} in Appendix \textcolor{red}{C} in the Supplementary Material). In fact, even when NPE was provided with thousands of runs, it still performed poorly (Appendix \textcolor{red}{C}). In contrast, as we demonstrate later, our neural feature Gaussian process approach performs well with as few as 200 simulations.   

\section{NEURAL FEATURE GAUSSIAN PROCESSES}
\label{sec:method}

We describe an approach to soil moisture model calibration that combines the strengths of Gaussian processes and deep neural networks. We have utilized a specific combination of architectures to build the feature extraction tool described in Section~\ref{subsec:DNN}.  The resulting equations of the calibration framework have been sketched out in Section~\ref{subsec:NFGPframework}, with Sections~\ref{subsec:NFGPEmul} and \ref{subsec:NFGPCalib} focusing on the emulation and calibration steps respectively. 

\subsection{Neural methods for spatio-temporal data}
\label{subsec:DNN}

\begin{figure}[t!]
  \centering
  \begin{subfigure}[b]{0.42\textwidth}
    \includegraphics[width=\textwidth]{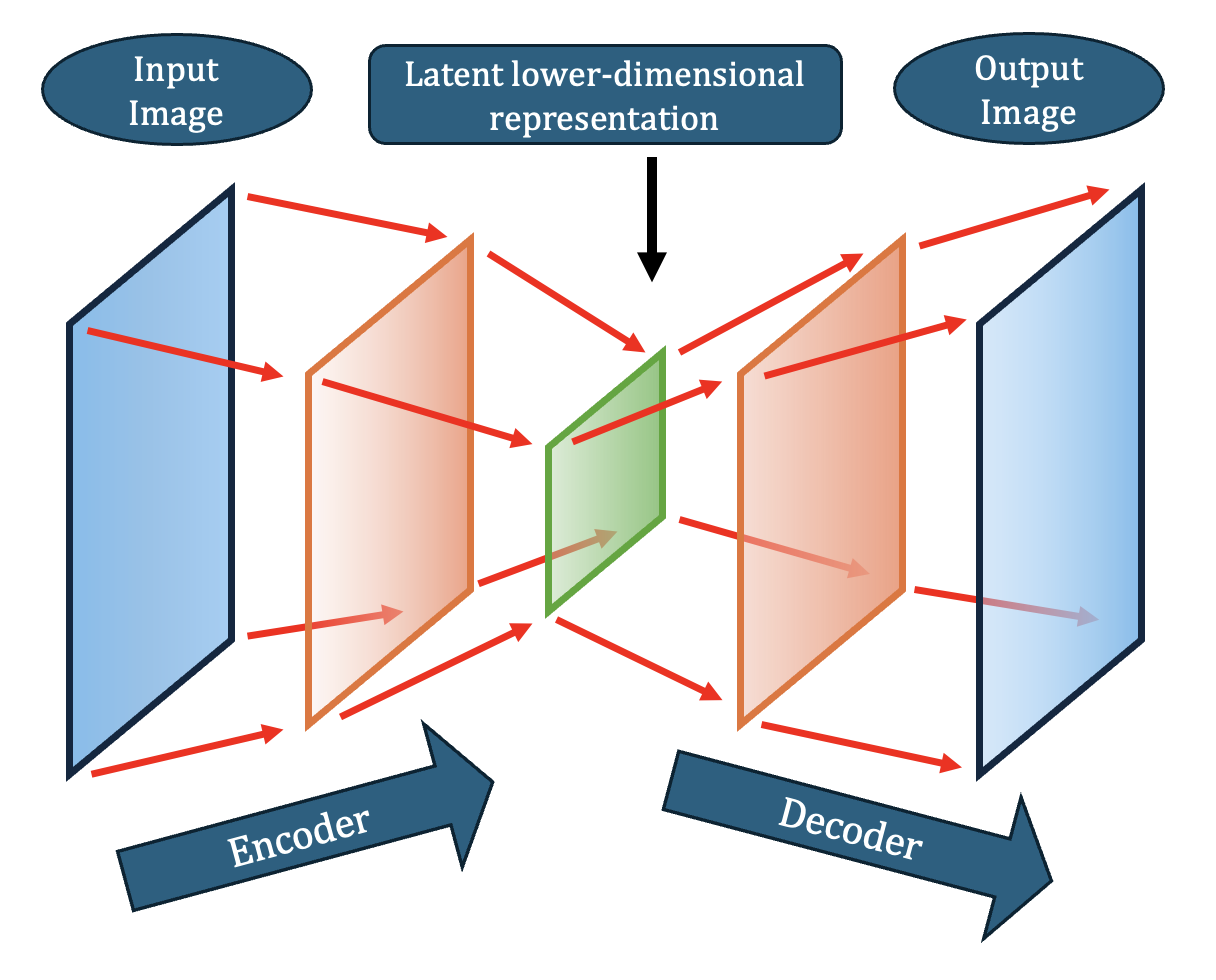}
    \caption{2D Convolutional Autoencoder}
    \label{fig:CAE}
  \end{subfigure}
  \hspace{0.1cm}
  \begin{subfigure}[b]{0.525\textwidth}
    \includegraphics[width=\textwidth]{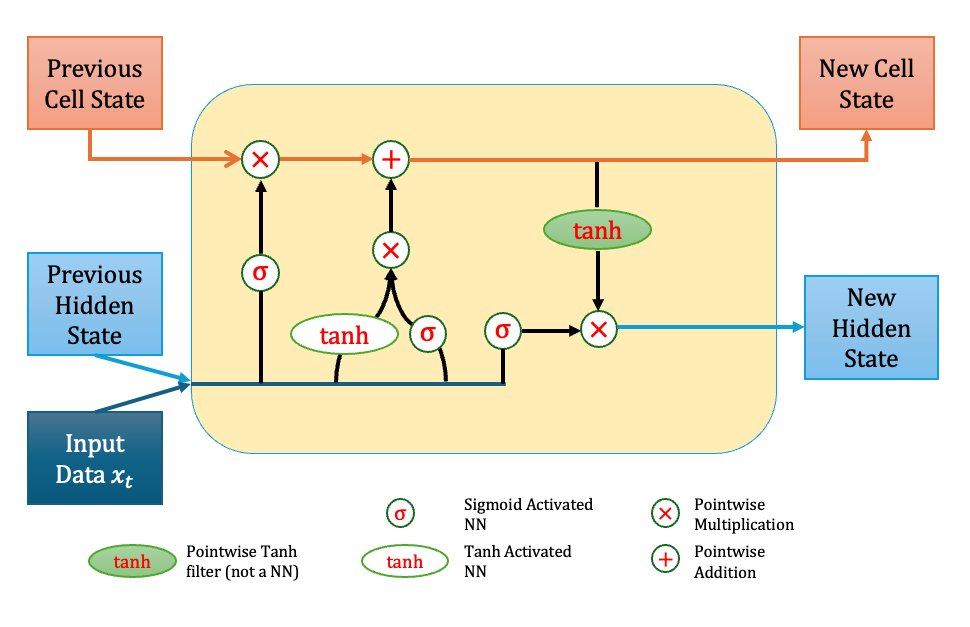}
    \caption{A single LSTM unit}
    \label{fig:LSTM}
  \end{subfigure}
  
  \vspace{0.3cm} 
  
  \begin{subfigure}[b]{1\textwidth}
    \centering
    \includegraphics[width=\textwidth]{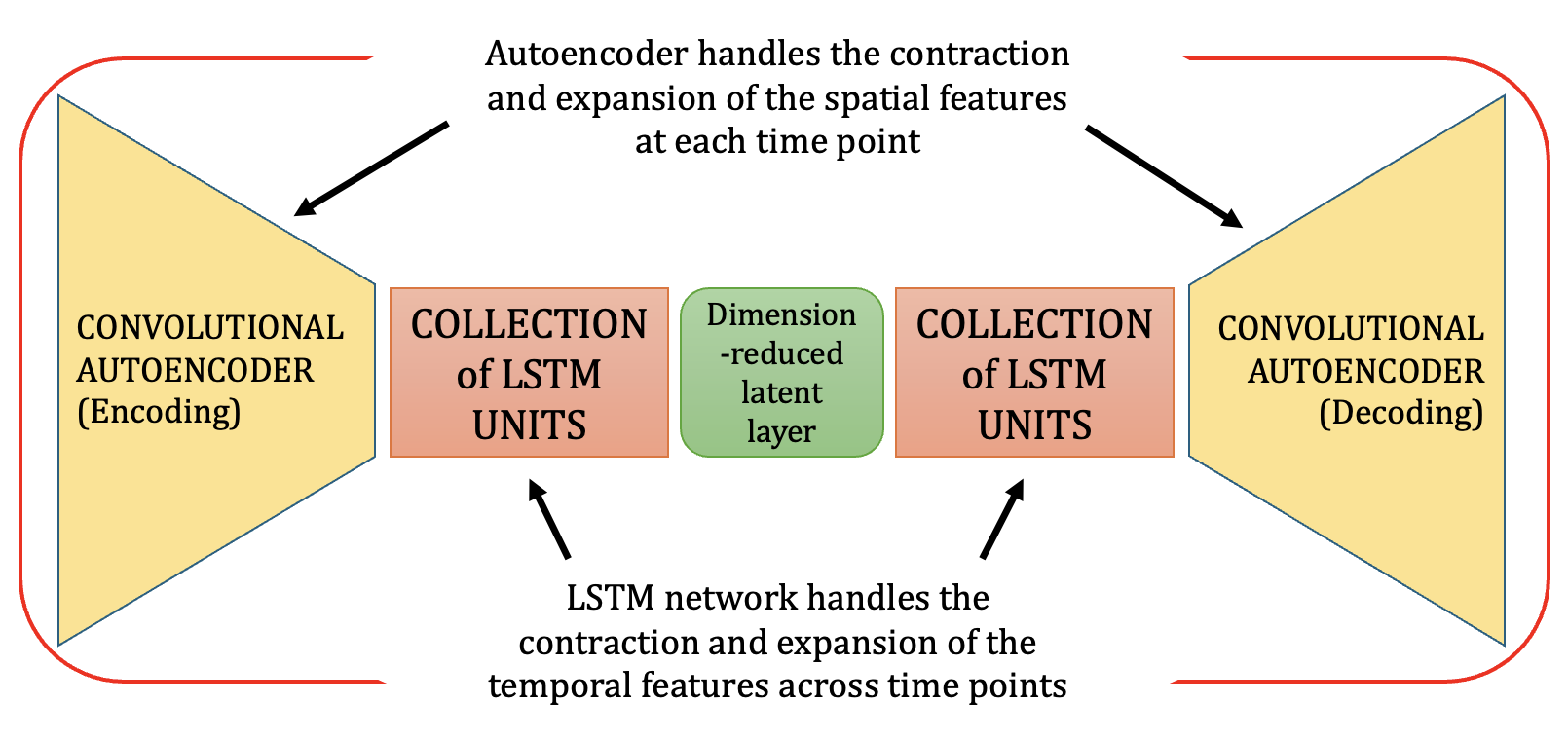}
    \caption{Combined deep learning architecture}
    \label{fig:arch}
  \end{subfigure}
  
  \caption{Overview of deep learning  framework used here. Top: Simple illustrations of the individual (a) 2D Convolutional Autoencoder and (b) an LSTM unit. Bottom: (c) Simplified diagram for the combined deep learning architecture used in our study. Our modified architecture sequentially integrates an autoencoder and LSTM units to capture spatiotemporal output dynamics.}
  \label{fig:DL_components_full}
\end{figure}

Deep neural networks have evolved into highly efficient architectures capable of bypassing immense algorithmic complexity for complex, high-dimensional tasks. To process spatial inputs, Convolutional Autoencoders (CAEs) compress and reconstruct this data while preserving critical spatial hierarchies \citep{masci2011stacked, zhang2018better} (Figure~\ref{fig:CAE}). Furthermore, to capture the sequential dynamics of such data, Long Short-Term Memory (LSTM) networks utilize internal gating mechanisms (Figure~\ref{fig:LSTM}) that explicitly retain information over extended sequences, overcoming the vanishing gradient limitations of standard recurrent architectures \citep{hochreiter1997long, gers2000learning}.

Our approach utilizes a sequential combination of a two-dimensional convolutional autoencoder (CAE) \citep{jiang2021deep} and LSTM network \citep{bhatnagar2022computer} to achieve dimensionality reduction. We refer to the use of neural network layers here  as neural feature extraction. Our aim to capture complex dependencies within spatio-temporal model runs is hence achieved by a layered structure. The CAE extracts features from the spatial maps for each time point and hence we are left with an object of dimension $28 \times 4 \times 5 \times 8 = 4480$. This enters the LSTM, which extracts temporal dependence and gives a $256$-dimensional reduced output. Thus, this CAE-LSTM network maps the high-dimensional input ($\sim 30,000$ dimensions) into a compressed latent representation of only $256$ dimensions, using the combined encoding operation $e(.)$, with the reduced space referred to as the ``encoded'' layer. The converse direction utilizes the LSTM first to expand the temporal features and then the decoding part of the CAE to decompress the spatial features. Hence, the latent layer is mapped to the original dimensionality, using the combined decoding operation $d(.)$. A schematic of this architecture is provided in Figure~\ref{fig:arch}. The encoder section (left) is used to map high-dimensional model outputs into the latent space, while the decoder (right) reconstructs these representations back into the original dimensionality. This reconstruction allows for direct comparison between the actual model output and the emulator's predictions. By training the Gaussian Process on the encoded layer of dimensionality $256$, we facilitate a significantly faster training process than would be possible in the original, high-dimensional setting.

\subsection{Sketch of the Nf-GP Framework}
\label{subsec:NFGPframework}

The feature extraction step reduced the working dimensionality in our calibration problem and we work on a lower dimensional subspace compared to the true size of the model outputs. Let $\mathbf{Z}^R$ denote the lower dimensional features extracted from the observations $\mathbf{Z}$, $\mathbf{Y^R(\theta)}$ represents the reduced features from \texttt{pyWBM} simulations. Under this modification, Equations~\ref{eq:calib}, \ref{eq:emulcalib} and \ref{eq:postcalib} are expressed as
\begin{equation}
    \begin{aligned}
        \mathbf{Z^R} &= \mathbf{Y^R}(\theta^*) + \tilde{\bm{\delta}}_\kappa + \tilde{\bm{\epsilon}}_\nu \\
        \mathbf{Z^R} &\approx \bm{\eta}^\mathbf{R}(\theta^*) + \tilde{\bm{\delta}}_\kappa + \tilde{\bm{\epsilon}}_\nu \\
        \pi(\theta, \cdot \mid \mathbf{Z^R}) &\propto \hat{\mathcal{L}}(\theta, \cdot; \mathbf{Z^R}) \cdot \text{prior}(\theta, \cdot)
    \end{aligned}
\end{equation}
where $\tilde{\bm{\delta}}_\kappa$ and $\tilde{\bm{\epsilon}}_\nu$ are the modified discrepancy and error terms, respectively, for the Nf-GP setup.

\subsection{Nf-GP Emulation Step}
\label{subsec:NFGPEmul}

The Gaussian Process (GP) surrogate in our study is trained on the encoded latent layer of reduced features using an exponential kernel combined with a white noise component. The kernel structure is defined as:
\begin{equation}
\text{Ker}(\mathbf{x_i}, \mathbf{x_j}) = \exp\left( - \sqrt{ \sum_{k=1}^{2} \dfrac{(x_{ik} - x_{jk})^2}{\ell_k^2} } \right) + \sigma_n^2 \delta_{ij}
\end{equation}

\noindent
where $\ell_k$ is the independent learned length scale for the $k^{th}$ parameter dimension, and $\sigma_n^2$ represents the estimated nugget or noise variance.

This neural feature extraction transforms the emulation task from a computationally infeasible problem into a manageable one. Before reduction, the mapping from parameters $(\theta_{1i}, \theta_{2i}),\forall i$ to model output involves a space of dimension $31360$; after reduction, the GP maps to a latent space of dimension $256$. This represents a dimensionality reduction by a factor of over $120$ and proves instrumental in fast GP training.  The neural features allow our method to capture complex spatio-temporal dependence and dynamics while preserving computational tractability. Further, we utilize a multi-target regression framework, wherein we fit a dedicated, independent Gaussian Process to each constituent dimension, simultaneously. This configuration allows the emulator to capture the specific sensitivity of individual latent features to the input parameters $(\theta_{1}, \theta_{2})$ while avoiding the computational overhead of modeling a high-dimensional joint distribution. Ultimately, this entire process results into what we term as the Neural Feature Gaussian Process (Nf-GP).

A primary advantage of this decoupled approach is its adaptability; each GP independently optimizes its own hyperparameters, such as the length scales $\ell_k$ and noise variance $\sigma_n^2$, ensuring a specialized fit for different components of the encoded signal. Furthermore, this architecture facilitates highly efficient parallel processing. Since each of the $256$ GPs can be trained and evaluated independently, the workload is distributed across multiple computational cores. This inherent scalability ensures that the emulator remains computationally efficient during the intensive likelihood evaluations required in the calibration phase, effectively bridging the gap between high-fidelity physical modeling and tractable statistical inference.


\begin{figure}[t!]
  \centering
  \includegraphics[width=1\textwidth]{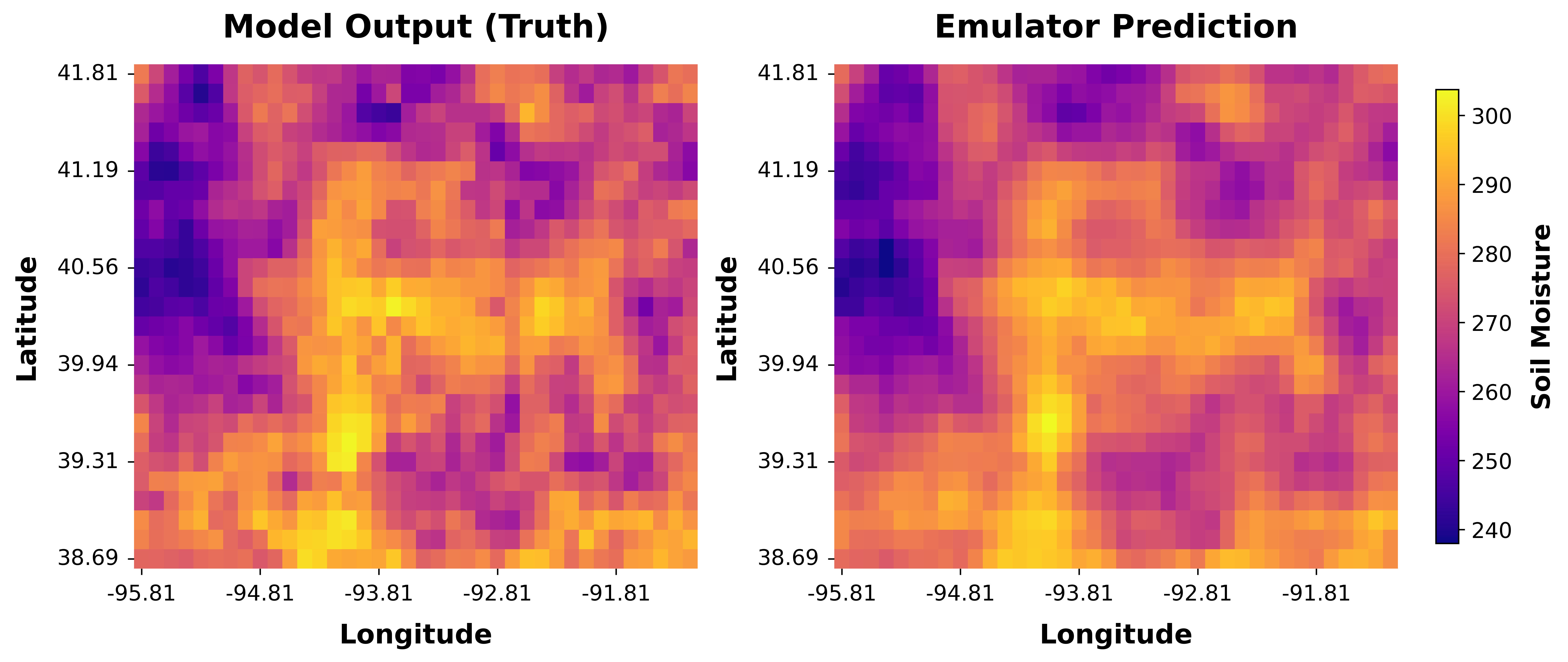}
  
  \vspace{0.5cm} 
  
  \includegraphics[width=1\textwidth]{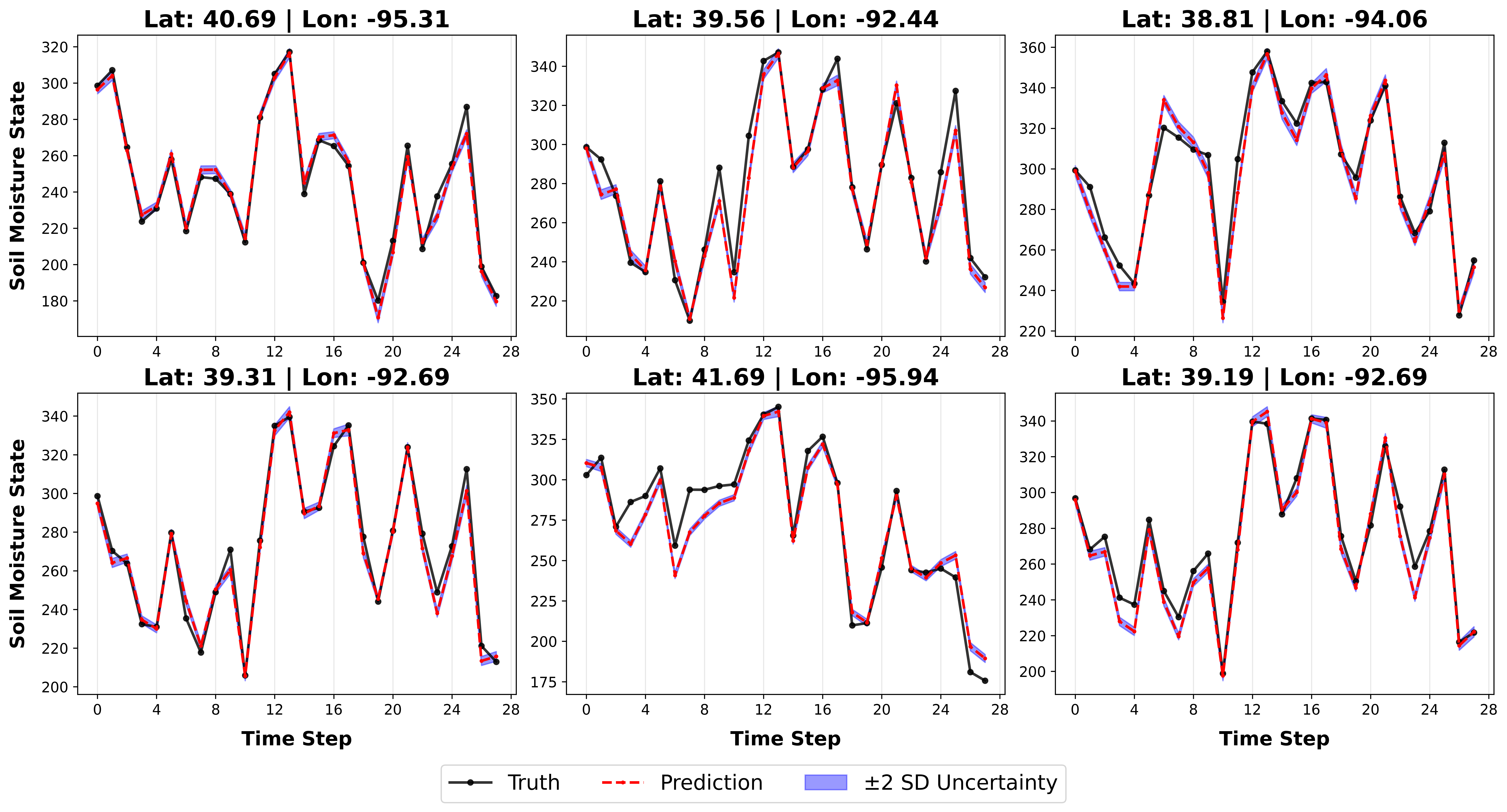}
  
  \caption{Assessment of emulator accuracy across spatial and temporal dimensions. (Top) Spatial map of time-averaged \texttt{pyWBM} model outputs (Left) and emulator predictions (Right) for the test parameter set. (Bottom) Temporal perspective of emulator performance on test inputs at 6 randomly chosen spatial locations. From either perspective, we observe strong predictive performance of our hybrid emulator, based on deep neural networks.}
  \label{fig:EmulAccuracy}
\end{figure}

To evaluate the predictive performance of the proposed emulator, we perform a validation check using a test configuration from the \texttt{pyWBM} model. We select a novel parameter pair, $(\theta_{1}^*, \theta_{2}^*)$, withheld from the training ensemble, and execute the physical model to generate the ground truth output: $Y^* = f(\theta_{1}^*, \theta_{2}^*)$. Simultaneously, we utilize the multi-target GP framework to predict the corresponding $256$-dimensional latent representation. This latent vector is subsequently processed through the decoding network, $d(\cdot)$, to reconstruct the high-dimensional emulator prediction, $\widehat{Y^*}$.

A direct comparison between $Y^*$ and $\widehat{Y^*}$ allows us to assess the accuracy of the combined CAE-LSTM-GP pipeline in capturing the complex spatial and temporal dynamics of the underlying physical system. This comparison is visualized in Figure~\ref{fig:EmulAccuracy}, which presents the spatial maps and temporal evolutions for the model output and the emulator prediction. The spatial comparison indicates that the emulator reconstructs the dominant geographic patterns in the decoded predictions. From this we have a heuristic that the latent representation captures the essential physics of the model. We do, however, observe a smoothing effect in the emulator outputs. This is attributed to the cumulative impact of two factors: the dimensionality reduction using the deep neural networks, which inherently filters out high-frequency spatial noise to prioritize salient features, and the interpolation properties of the Gaussian Process, which favors smooth functional transitions in the parameter space. Despite this slight reduction in fine-scale variability, the emulator demonstrates sufficient spatial fidelity to serve as a helpful surrogate for the Bayesian calibration process. In the same figure we also look at temporal comparisons at six randomly chosen points in space. This further supports the accuracy of our emulator, evident from the time series plots of the truth and the predicted soil moisture.

\subsection{Nf-GP Calibration Step}
\label{subsec:NFGPCalib}

We formulate our calibration problem based on the reduced-dimensional neural feature Gaussian process framework. The objective is to calibrate the parameter vector $\boldsymbol{\theta} = \{W_{cap}, W_{wp}\}$ using Bayesian inference. Given the observed data $\mathbf{Z} \in \mathbb{R}^{31360}$, we first obtain its latent representation $\mathbf{Z^R} \in \mathbb{R}^{256}$ via the encoder network $e(\cdot)$. We assume independent uniform priors for the parameters:
\begin{equation}
W_{cap} \sim \mathcal{U}(100, 400), \quad W_{wp} \sim \mathcal{U}(100, 310)
\end{equation}

We first demonstrated the failure of NPE methods on this setup, detailed in Appendix \textcolor{red}{C}. Our calibration framework is tested on simulated examples, as shown in Section~\ref{sec:applicationsimulated}. Finally it is applied on the observation data in Section~\ref{sec:applicationSMAP}. 

Parameter space exploration is hence conducted via a Markov Chain Monte Carlo (MCMC) algorithm using a bivariate normal random walk proposal, \(\boldsymbol{\theta}_{proposed} = \boldsymbol{\theta}_{current} + \mathcal{N}\left(\mathbf{0}, \text{diag}(s_1^2, s_2^2)\right)\), 
where $s_1$ and $s_2$ are proposal standard deviations. At each proposed parameter set $\boldsymbol{\tilde\theta}$, the multi-target GP emulator provides the predictive mean $\mu_i(\boldsymbol{\tilde\theta})$ and variance $\sigma_i^2(\boldsymbol{\tilde\theta})$ for each latent feature $i \in \{1, \dots, 256\}$. The specific likelihood formulations for each scenario are detailed in the next subsections; however, across all scenarios, we encounter a fundamental challenge. While the autoencoder drastically compresses the spatial output to $d=256$ latent features, these features retain significant collinearity. Treating them as strictly independent in the likelihood evaluation introduces a severe information over-counting bias, which artificially inflates the log-likelihood gradients and leads to pathologically narrow posterior credible intervals. 

To rectify this overconfidence, we apply a magnitude adjustment grounded in Generalized Bayesian Inference \citep{ribatet2012bayesian, bissiri2016general}. We scale the composite log-likelihood by a tempering factor $\omega = d_{\text{eff}} / d$, where $d_{\text{eff}}$ represents the effective spatial degrees of freedom. This modification flattens the artificially sharp likelihood surface, yielding honest physical uncertainty bounds and restoring MCMC sampling efficiency without altering the Maximum A Posteriori (MAP) parameter estimates. A theoretical justification of this adjustment framework is provided in Appendix \textcolor{red}{A}.

We conducted $200,000$ MCMC iterations to explore the posterior distribution of the soil parameters in each setup, eliminating the first $2,000$ as burn-in samples. The chain efficiency was assessed using Effective Sample Size (ESS) metrics. We aimed to run MCMC long enough to obtain at least $4,000$  effective samples  \citep{gong2016practical}. Convergence diagnostics like trace plots and autocorrelation plots are provided in Appendix \textcolor{red}{D}. We also validate the Bayesian calibration through posterior predictive checks by propagating posterior samples through the Gaussian Process emulator. Posterior predictive checks are provided in Appendix \textcolor{red}{E}. After the analysis, we observe the MCMC chains indicate strong performance of the Bayesian Calibration framework. The framework demonstrates that across both synthetic and empirical SMAP datasets, with over 96\% of target latent features falling within the 95\% predictive envelope. In the following Sections~\ref{sec:applicationsimulated} and \ref{sec:applicationSMAP}, we shall explore the simulated examples and the application on SMAP dataset, in detail.

\section{APPLICATION TO SIMULATED DATA}
\label{sec:applicationsimulated}

Before applying our framework to the real data scenario, we use simulated examples to test the performance of our method. To validate our framework, we perform a ``perfect model experiment.'' In this setup, we utilize a test run from the \texttt{pyWBM} model at $(\theta_{1}^*, \theta_{2}^*)$ as synthetic observed data, allowing us to evaluate whether the calibration process can successfully recover a known ground-truth parameter set. We consider two scenarios: one without discrepancy modeling (Section~\ref{subsec:NoDicrepancy}) and the other with an added manual bias, triggering a pseudo-discrepancy modeling (Section~\ref{subsec:ManualDicrepancy}).

\subsection{Ideal ``No Discrepancy'' scenario}
\label{subsec:NoDicrepancy}

The first situation involves a setup which does not model the discrepancy  which means it assumes that there does not exist a data-model bias. This is a natural assumption since the ``data'' is actually a model output itself. Under the assumption of independence in the latent space, the log-likelihood of the observed encoded vector $\mathbf{z}$ is defined as:\\
\begin{equation}
\ln \mathcal{L}(\boldsymbol{\tilde\theta} \mid \mathbf{Z^R} = \mathbf{z}) = \sum_{i=1}^{256} \left[ -\ln(\sigma_i(\boldsymbol{\tilde\theta}) \sqrt{2\pi}) - \dfrac{(z_i - \mu_i(\boldsymbol{\tilde\theta}))^2}{2\sigma_i(\boldsymbol{\tilde\theta})^2} \right] * \dfrac{d_{eff}}{256}
\end{equation}

\begin{figure}[b!]
  \centering
  \begin{subfigure}[b]{0.485\textwidth}
    \includegraphics[width=1\textwidth]{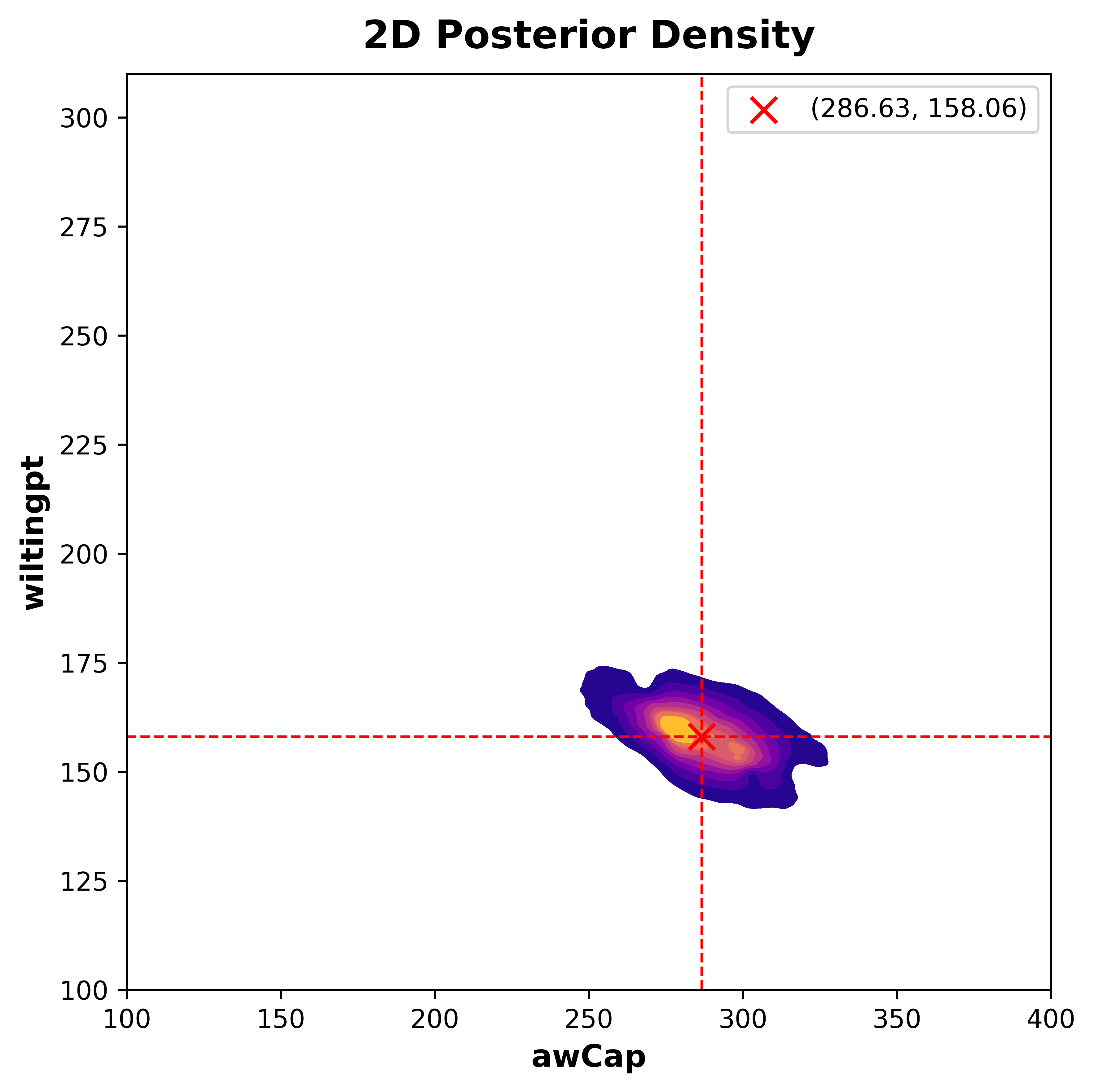}
    \caption{}
    \label{fig:2Dposterior_nodisc}
  \end{subfigure}
  \hspace{0.1cm}
  \begin{subfigure}[b]{0.485\textwidth}
    \includegraphics[width=1\textwidth]{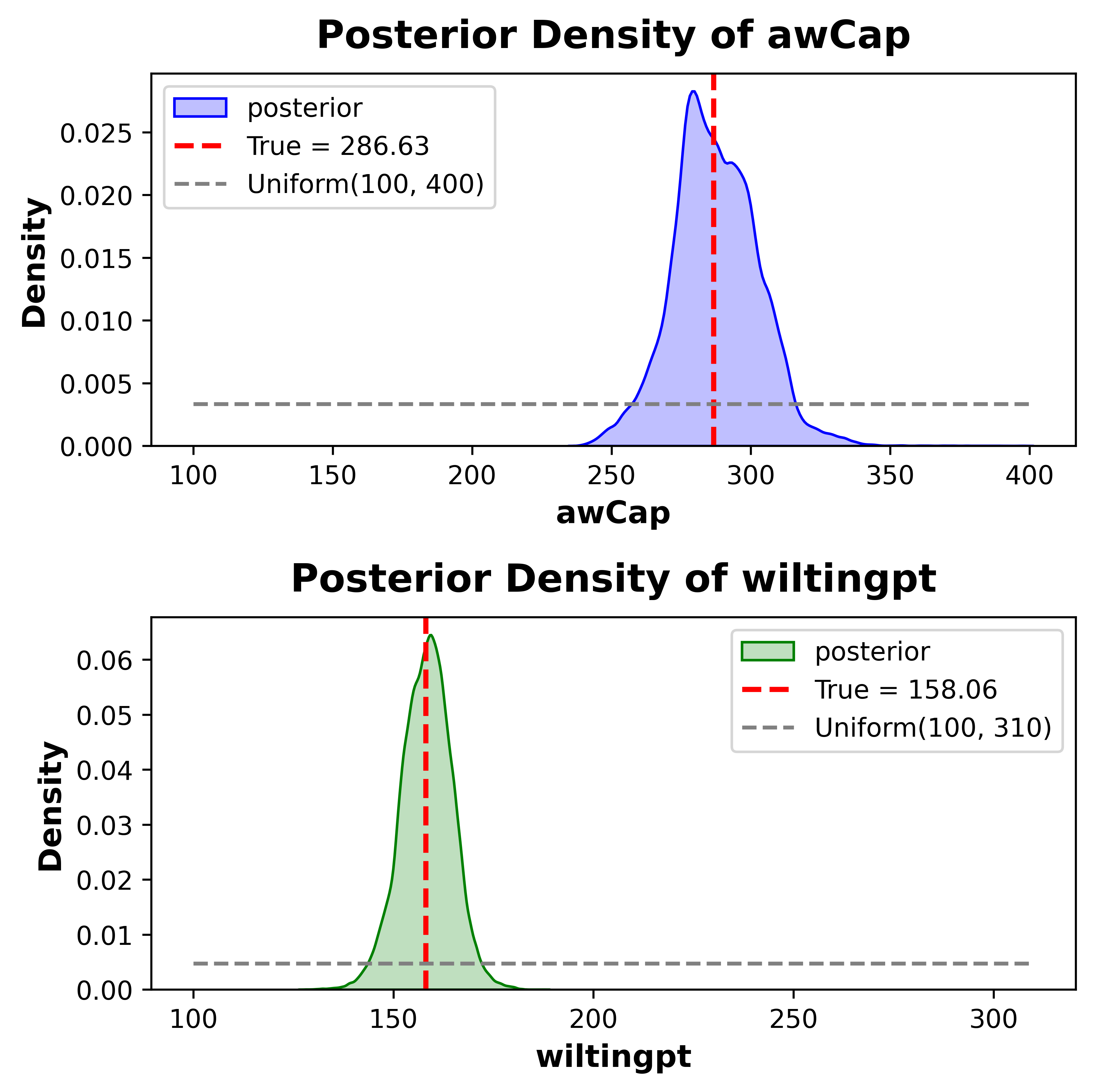}
    \caption{}
    \label{fig:1Dposterior_nodisc}
  \end{subfigure}
  \caption{Perfect Model Experiment with no discrepancy model: (a) 2-dimensional KDE plot for the joint posterior distribution for the parameters, (b) 1-dimensional marginal posteriors for the parameters. Red lines and cross indicate the truth. The posterior concentrates closely around the truth.}
  \label{fig:Posterior_nodisc}
\end{figure}

This likelihood, combined with the priors, allows us to sample from the posterior distribution and quantify the uncertainty in our soil moisture parameter estimates. The effective sample sizes are greater than $10,000$ for each parameter.

The joint two-dimensional posterior distribution is presented in Figure~\ref{fig:2Dposterior_nodisc}. In this perfect model experiment, the true parameter values $(\theta_{1}^*, \theta_{2}^*) = (286.63, 158.06)$ are denoted by a red cross. The proximity of the truth to the posterior peak indicates that the calibration framework accurately identifies the underlying parameters from high-dimensional spatio-temporal data. Similarly, the marginal distributions displayed in Figure~\ref{fig:1Dposterior_nodisc} demonstrate that the posterior density is correctly centered around the ground truth, confirming the good performance of our latent-space-based Bayesian inference.

\subsection{Adding ``manual discrepancy'' to simulated example}
\label{subsec:ManualDicrepancy}

Transitioning from the ideal, discrepancy-free calibration in Section \ref{subsec:NoDicrepancy}, we now introduce a controlled ``manual discrepancy'' scenario. This setup mimics a realistic calibration problem where the physical model exhibits a systematic structural error compared to the observed reality. To construct the synthetic observations, we superimpose a deterministic, spatially varying bias field onto the true simulated soil moisture. Specifically, we define a two-dimensional bilinear spatial mask that peaks in the Northwest corner of the domain and linearly decays to zero in the Southeast. This structural discrepancy is scaled by a maximum bias magnitude of $0.1$. Finally, to account for instrumental uncertainty, the biased spatial field is further corrupted by independent, identically distributed Gaussian measurement noise, $\epsilon \sim \mathcal{N}(0, 0.005^2)$, yielding the final synthetic observation matrix $\mathbf{Z}$.

\begin{figure}[b!]
  \centering
  \begin{subfigure}[b]{0.485\textwidth}
    \includegraphics[width=1\textwidth]{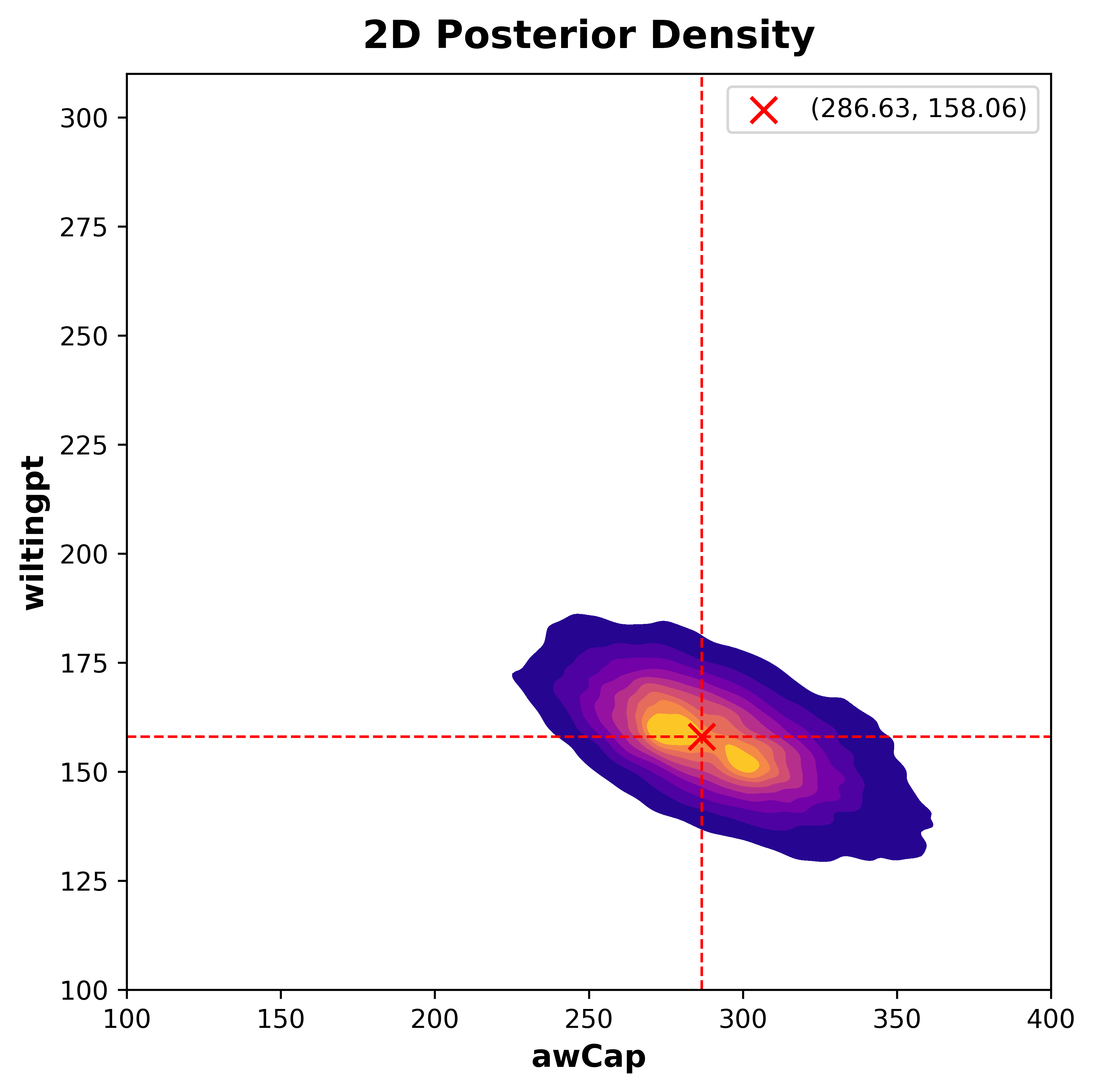}
    \caption{}
    \label{fig:2Dposterior_manualdisc}
  \end{subfigure}
  \hspace{0.1cm}
  \begin{subfigure}[b]{0.485\textwidth}
    \includegraphics[width=1\textwidth]{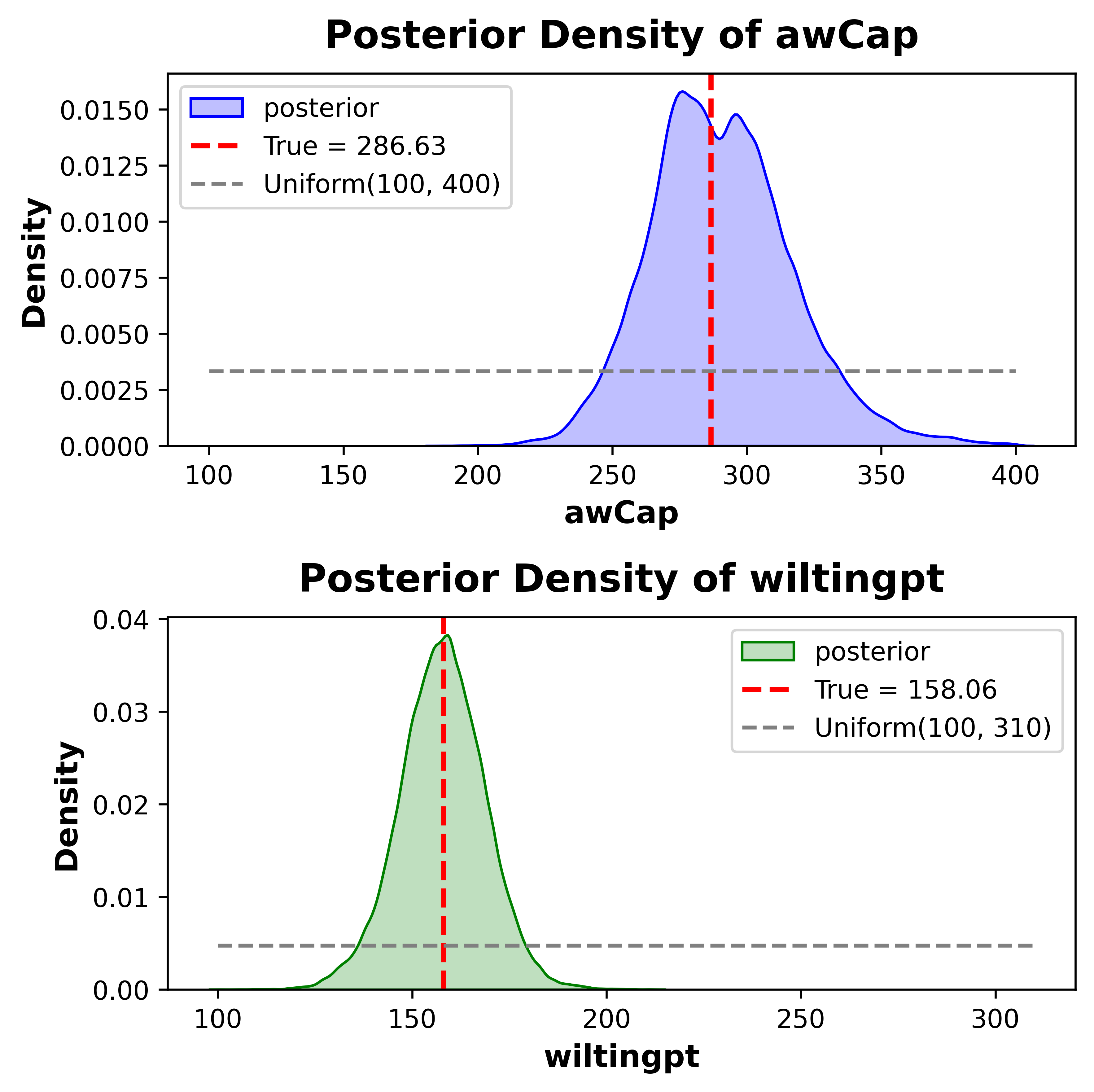}
    \caption{}
    \label{fig:1Dposterior_manualdisc}
  \end{subfigure}
  \caption{Perfect Model Experiment with manual bias added: (a) 2-dimensional KDE plot for the joint posterior distribution for the parameters, (b) 1-dimensional marginal posteriors for the parameters. Red lines and cross indicate the truth. Posterior concentrates around the truth but with higher uncertainty, due to added bias.}
  \label{fig:Posterior_manualdisc}
\end{figure}

To account for systematic structural bias, we introduce a low-rank discrepancy model within the latent space, in a approach similar to process convolutions explained in \cite{higdon1998process}. We extract the top $r=25$ principal components from the empirical covariance of the latent training data to form a fixed basis matrix, $\mathbf{K} \in \mathbb{R}^{d \times r}$. The discrepancy is modeled as a zero-mean Gaussian process projected onto this basis, scaled by an inferred global variance parameter $\kappa$. Consequently, the total latent covariance matrix transforms from the strictly diagonal emulator variance, $\mathbf{\Sigma}(\boldsymbol{\theta})$, into a dense structure that formally captures spatial cross-correlations:
\(\mathbf{\Sigma}^* = \mathbf{\Sigma}(\boldsymbol{\theta}) + \kappa \mathbf{K}\mathbf{K}^T\).

The calibration objective updates to evaluating the marginal likelihood $\mathbf{Z^R} \sim \mathcal{N}(\bm{\mu}(\boldsymbol{\theta}), \mathbf{\Sigma}^*)$, where $\mathbf{Z^R}$ is the observed latent state. Because direct inversion of the dense $d \times d$ matrix $\mathbf{\Sigma}^*$ at every MCMC step is computationally prohibitive, we employ the Woodbury matrix identity and the Matrix Determinant Lemma. This mathematical transformation reduces the dense inversion complexity from $\mathcal{O}(d^3)$ to $\mathcal{O}(r^3)$. Since $r \ll d$, this ensures the likelihood evaluation remains highly efficient. The complete log-likelihood evaluated at each MCMC step is defined as:
\begin{equation}
\ln \mathcal{L}(\boldsymbol{\theta}, \kappa \mid \mathbf{Z^R}) = - \dfrac{1}{2} \left( \log |\mathbf{\Sigma}^*| + \text{Exponent} + d \log(2\pi) \right) \times \left( \dfrac{d_{\text{eff}}}{256} \right)
\end{equation}
The complete algebraic derivation and computational details of this accelerated formulation are provided in Appendix \textcolor{red}{B}. The effective sample sizes are more than $5000$ for all the parameters and hyperparameters. The posterior distribution is presented in Figure~\ref{fig:Posterior_manualdisc}. In this case too, the true parameter values $(\theta_{1}^*, \theta_{2}^*) = (286.63, 158.06)$ are denoted by a red cross. We find that in each of the cases we consider, our approach recovers a posterior density concentrated around the true parameter setting. 

\section{APPLICATION TO SMAP DATA}
\label{sec:applicationSMAP}

\begin{figure}[b!]
  \centering
  \begin{subfigure}[b]{0.485\textwidth}
    \includegraphics[width=1\textwidth]{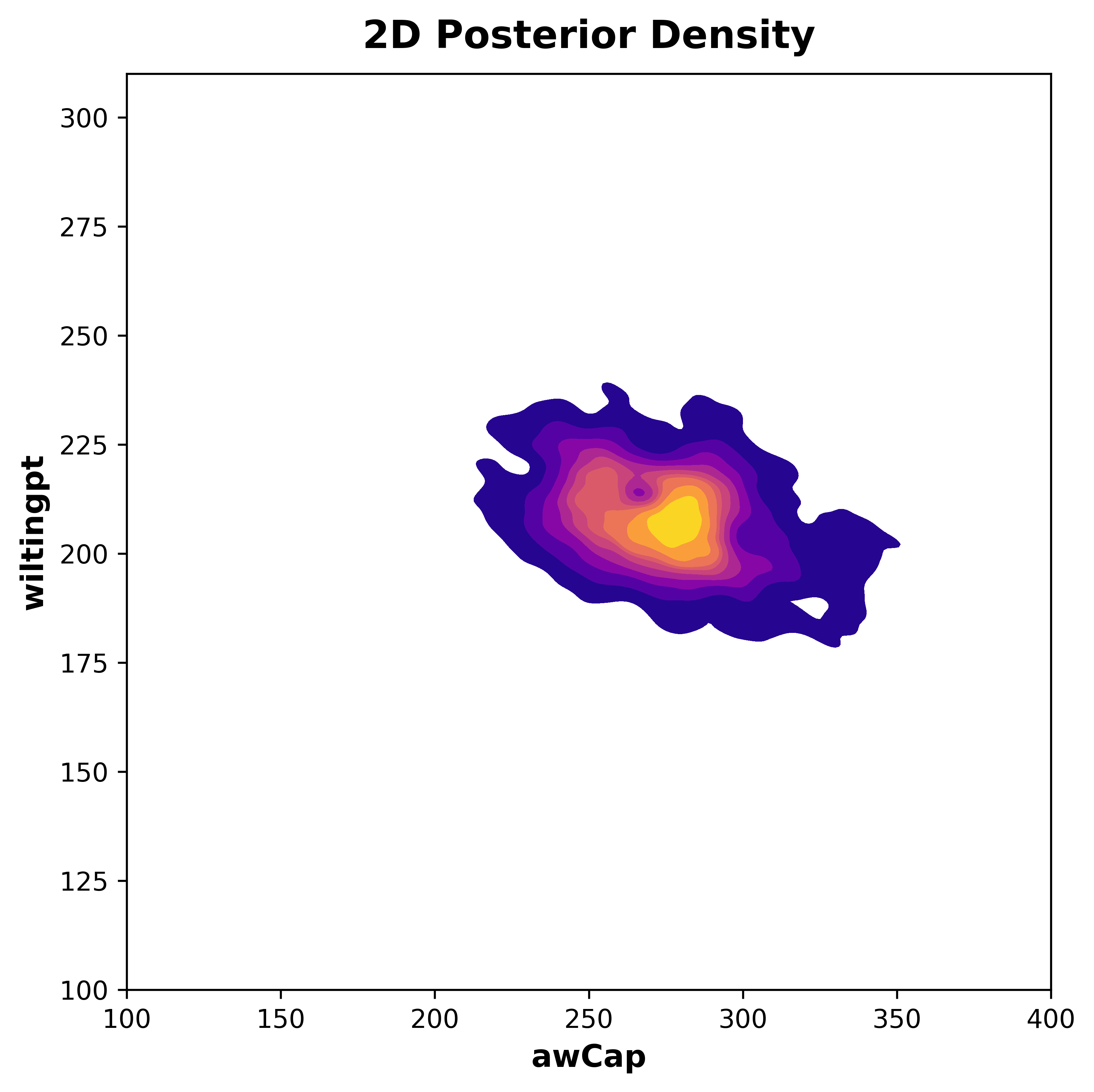}
    \caption{}
    \label{fig:2Dposterior_data}
  \end{subfigure}
  \hspace{0.1cm}
  \begin{subfigure}[b]{0.485\textwidth}
    \includegraphics[width=1\textwidth]{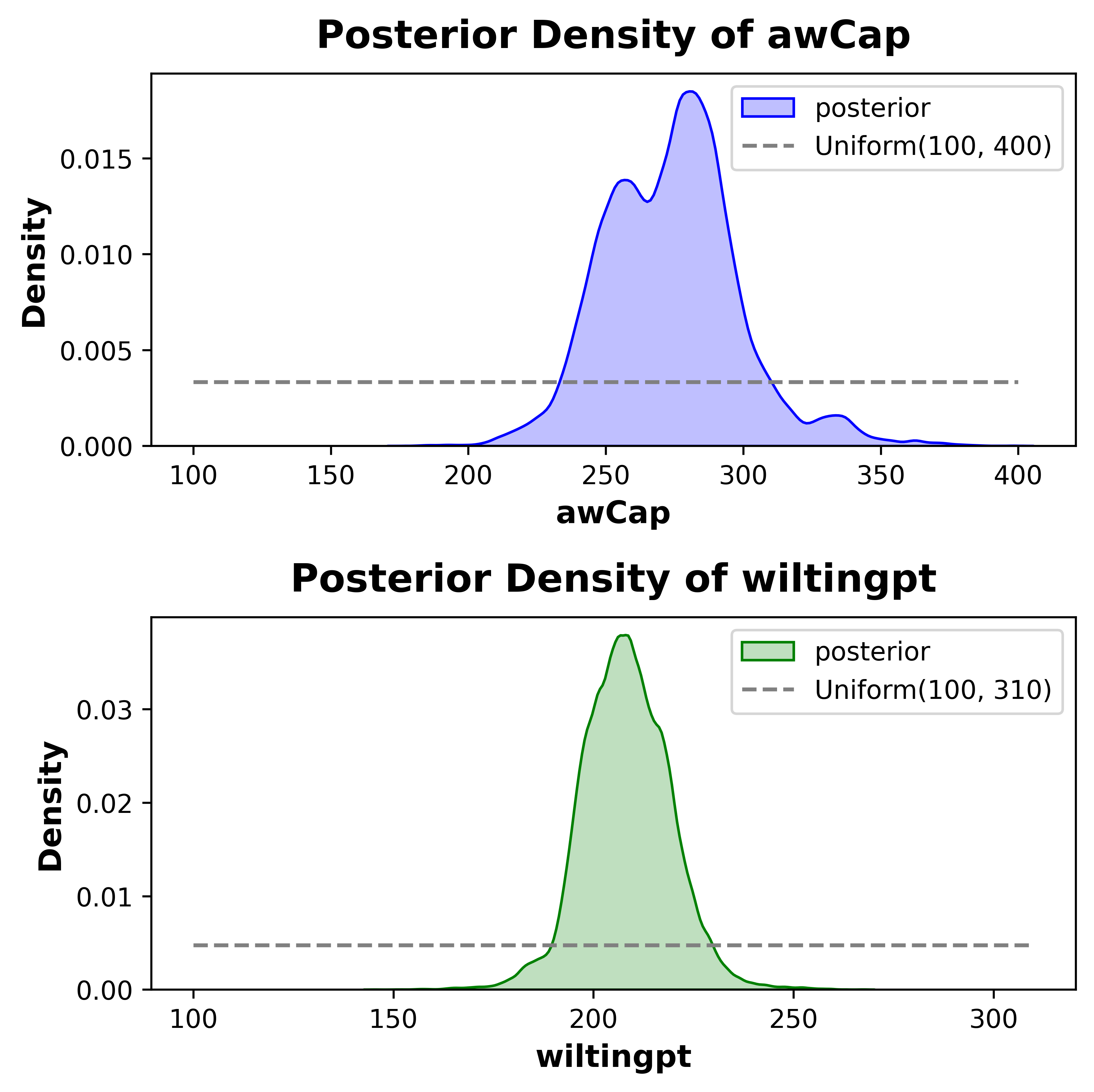}
    \caption{}
    \label{fig:1Dposterior_data}
  \end{subfigure}
  \caption{Real calibration dataset (SMAP): (a) 2-dimensional KDE plot for the joint posterior distribution for the parameters, (b) 1-dimensional marginal posteriors for the parameters.}
  \label{fig:Posterior_data}
\end{figure}

We now apply our calibration framework to real soil moisture SMAP dataset  described in Section~\ref{subsec:SMAP}.  We perform Bayesian calibration to infer the physical parameters conditioned on these aggregated SMAP observations. We model discrepancy using the process convolution approach explained in Section~\ref{subsec:ManualDicrepancy}. Our computational approach closely follows the approach for calibration with simulated data. The resulting  MCMC algorithm demonstrates excellent mixing, yielding effective sample sizes over $6,000$ for the two physical parameters and the discrepancy parameter $\kappa$. The resulting posterior distributions are presented in Figure~\ref{fig:Posterior_data}. We observe that the parameters are mostly concentrated around a single mode. The modal value for the calibrated available water capacity ($W_{cap}$/\texttt{awCap}) is around $280$ mm/m and the same for wilting point ($W_{wp}$/\texttt{wiltingpt}) is approximately $210$ mm/m. Because our prior is weakly informative, the posterior indicates that the data provide substantial information about the parameters. The values retrieved from our analysis reflect higher estimates than averages derived from the National Resources Conservation Service (NRCS) Soil Survey Geographic (SSURGO) database for both available water capacity (169$\pm$44 mm/m) and wilting point (182$\pm$ 57 mm/m)  \citep{soil_survey_staff_soil_2020}.  Retrieved values for the wilting point exhibit notable overlap with observed wilting point values from soil surveys in the domain and deviation may be attributable to selection biases of high wilting point soils in the domain.  However, retrieved values for available water capacity exceed observed values by large margins that likely reflect structural differences in the formulation of soil moisture calculations in pyWBM and the land-surface model used to infer root-zone soil moisture to depth from data assimilation of the SMAP instrument \citep{de_lannoy_updated_2014}.

The posterior distributions of parameters $W_{cap}$ and $W_{wp}$
 produced by our calibration approach characterize our knowledge of these parameters with uncertainties, which is very helpful in a number of ways. 
These posteriors are needed to  understand the full decomposition of uncertainties in projected soil moisture.  Uncertainties in soil moisture simulation can be propagated  through 
 downstream models and analyses to impact estimates of other hydrologic flows as well as key aspects of crop production \citep{haqiqi2025global} or crop failure\citep{CisnerosPineda2026}. 
Previous assessments of uncertainty using pyWBM \citep{lafferty2025combined} lacked a comprehensive characterization of parametric uncertainty, and therefore may have underestimated its relative importance compared to uncertainties in projected future atmospheric forcings and historical observational reconstructions. The approach presented here facilitates careful estimates of crop suitability under novel drought projections, where interactions among hydrologic, agronomic, and meteorologic systems are paramount. Previous cross-system simulation studies often treat parameters as fixed and known \citep{chiarelli_probabilistic_2026, kraklow_impact_2025}, which can overstate crop reliability.



\subsection*{Computing Notes}
\label{sec:computation}

The training phase of our approach, which is based on just model simulations, is highly efficient: the combined process of training the deep learning framework and fitting the multi-target Gaussian process to the ensemble was completed in a few minutes. This rapid surrogate training was achieved by parallelizing the GP regression across multiple processing cores utilizing the \texttt{MultiOutputRegressor} module in scikit-learn, which fits independent models to each latent target. Moreover, the neural network training phase was amortized --- the training needs to be done only once and the information from the neural model fit can be utilized  for any new dataset, avoiding retraining the architecture every time.  Subsequently, the MCMC sampling phase, consisting of $2 \times 10^5$ iterations, required roughly $10$ hours. Without the dimensionality reduction provided by the neural network bottleneck and the decoupled GP architecture, evaluating this volume of MCMC iterations directly on the raw 31,360-dimensional model output would be computationally prohibitive. \blind{All computations were executed in Python on the RoarCollab high-performance computing cluster maintained by the Institute for Computational and Data Sciences (ICDS) at the Pennsylvania State University.} 

\section{DISCUSSION}
\label{sec:discussion}

Soil moisture is fundamental to understanding and projecting future water availability, droughts, and floods. While recent hydrology models have made major strides in simulating these dynamics, realizing their full potential depends on rigorous spatio-temporal calibration. Calibrating against full space-time fields is essential for capturing localized physical and seasonal features, as opposed to aggregated summary statistics. The Nf-GP approach we describe here is promising because it allows researchers to more routinely use spatiotemporal observations to calibrate hydrology models based on a relatively small number of simulations. Careful modeling of discrepancies and uncertainties not only lead to careful estimates of parameters and more rigorous projections based on models, they also have potential for guiding further modeling and data collection and processing endeavors. High-dimensional spatiotemporal model output and observations are common across many disciplines, particularly the environmental sciences and we expect the Nf-GP approach to be useful beyond the problems considered in this paper. 

Our work has some caveats. The deep learning technique to compress the space-time model outputs and data preserves the information well but, like any such approach, inevitably leads to some information loss. 
There are multiple observational data sets that are potentially useful for calibrating this model. It would be valuable to compare and contrast how our calibration approach works in the context of these different data since each has its strengths and weaknesses; we intend to explore this in a future study. 
We have made the simplifying assumption  that the parameters are constant across  space, which is reasonable for the limited region we consider in this paper. A natural extension of this work is scaling to larger spatial regions, which  introduces the more challenging  open problem of calibrating spatially varying parameters. 

There are several interesting avenues for future application of the Nf-GP framework. Nf-GP uses deep neural networks for feature extraction and as a result is well-equipped to handle massive, non-Gaussian model outputs. These may include precipitation extremes, ecological count data, or binary wildfire and disease incidence. Standard GP emulators struggle in these areas because they rely on Gaussian assumptions in the output space. Within the Nf-GP framework, modest adjustments to the neural network architecture or loss function can map complex, non-Gaussian outputs into a well-behaved, approximately Gaussian latent space, allowing the GP emulation and calibration to proceed with minimal modification. More broadly, the utility of Nf-GP extends well beyond gridded spatiotemporal environmental data. Any discipline relying on computationally expensive simulators with high-dimensional, structured outputs can benefit from this hybrid approach. For example, in multivariate settings like climate systems, multi-compartment epidemiological models, or engineering simulations, deep neural network based feature extraction can compress correlated output variables before GP emulation. Similarly, the framework can also be adapted to high-dimensional functional or spectral data as in remote sensing and astrophysics as well as non-Euclidean domains like power grids using graph neural networks. Across these diverse settings, Nf-GP offers a practical and statistically viable path towards fast calibration and rigorous uncertainty quantification. Finally, the Nf-GP framework streamlines calibration across diverse data types. Rather than developing bespoke methods and computational algorithms for each new problem, researchers can simply select an appropriate neural network architecture --- a more tractable task supported by well-established guidelines.

\blind{\section*{FUNDING STATEMENT}

This work was supported by the U.S. Department of Energy, Office of Science, Biological and Environmental Research Program, Earth and Environmental Systems Modeling, MultiSector Dynamics under Cooperative Agreement DE-SC0022141.

\section*{ACKNOWLEDGMENTS}

We are grateful for the support of Dr. Rob Nicholas and Dr. Lidiia Iavorivska from the Program on Coupled Human and Earth Systems (PCHES) research group; PCHES  provided the opportunity for this interdisciplinary collaboration. We  acknowledge Matthew Lisk for support with allocation of resources on the HPC RoarCollab Server. We are grateful to  Dr. Ryan Sriver and Tahsina Alam for helpful discussions. Portions of this manuscript were edited or enhanced using Google Gemini Pro for language and grammar refinement and for improving Figure~\ref{fig:schematicpywbm}. All AI-assisted content was critically reviewed, verified, and revised by the authors, who assume full responsibility for the accuracy, integrity, and final content of the manuscript.

\section*{DATA AVAILABILITY STATEMENT}

The data that support the findings of this study are openly available in \href{https://drive.google.com/drive/folders/1x38rxe8jKg2A7n7h_YSUf2bipd2Zgy6p?usp=drive_link}{[Link to Data]}.

\section*{DISCLOSURE}

The authors declare no potential conflict of interest.}

\section*{SUPPLEMENTARY MATERIAL}

The supplementary material, containing the appendices, has been provided as a separate document.

\baselineskip=14pt
\bibliographystyle{apalike}

\bibliography{ref}

\end{document}


\doublespacing

\begin{center} {\Large{Supplement to ``Neural Feature Gaussian Processes for Calibrating a Soil Moisture Model''}}
\end{center}

\begin{center}
  \large
  Anis Pakrashi$^{1}$, Murali Haran$^{1}$, Shan Zuidema$^{2}$ \\[1.5em]
  
  \footnotesize
  $^{1}$ Department of Statistics, The Pennsylvania State University, University Park, Pennsylvania 16802, USA. \\
  $^{2}$ Earth Systems Research Center, Institute for the Study of Earth, Oceans, and Space, The University of New Hampshire, Durham, New Hampshire 03824, USA.
\end{center}

\vspace{1cm}

\noindent
{\LARGE\bfseries Appendices}

\begin{appendix}
\doublespacing

\section{Information-Corrected Likelihood Framework}
\label{app:InfoOvercounting}

\textbf{Step 1: Definition of True vs. Misspecified Likelihoods}\\
Let $\mathbf{Z^R} \in \mathbb{R}^d$ denote the $d = 256$ latent bottleneck features generated by the CAE-LSTM network, and let $\bm{\mu}(\theta)$ denote the mean feature vector predicted by the Gaussian Process emulators given the physical parameter vector $\theta = [\text{awCap}, \text{wiltingpt}]^T$. 

Assuming a Gaussian error structure, the true log-likelihood (omitting constants) uses the full $d \times d$ covariance matrix $\mathbf{\Sigma}$:
\begin{equation}
\log L_{\text{true}}(\theta) = -\dfrac{1}{2} \left(\mathbf{Z^R} - \bm{\mu}(\theta)\right)^T \mathbf{\Sigma}^{-1} \left(\mathbf{Z^R} - \bm{\mu}(\theta)\right)
\end{equation}

When the log-probabilities of each dimension are summed independently during MCMC evaluation, the off-diagonal covariance terms are implicitly dropped. This defines a misspecified diagonal covariance matrix $\mathbf{D} = \text{diag}(\sigma_1^2, \sigma_2^2, \dots, \sigma_d^2)$, where $\mathbf{D}_{ii} = \mathbf{\Sigma}_{ii}$. In spatial statistics, this is known as a pseudo-likelihood:
\begin{equation}
\log L_{\text{mis}}(\theta) = -\dfrac{1}{2} \left(\mathbf{Z^R} - \bm{\mu}(\theta)\right)^T \mathbf{D}^{-1} \left(\mathbf{Z^R} - \bm{\mu}(\theta)\right) = -\dfrac{1}{2} \sum_{i=1}^d \dfrac{\left(Z^R_i - \mu_i(\theta)\right)^2}{\sigma_i^2}
\end{equation}

\noindent
\textbf{Step 2: The Limiting Case of Total Spatial Co-dependence}\\
Consider the limiting case where the spatial fields are perfectly correlated across dimensions. Because the latent features are globally standardized, the marginal variances are identical ($\sigma_i^2 = \sigma^2$) and the correlation between any two distinct features $i \neq j$ approaches unity ($\rho_{ij} \to 1$). Here, the true covariance matrix reduces to a rank-1 singular matrix scaled by a matrix of ones, $\mathbf{J}_{d \times d}$:
\begin{equation}
\mathbf{\Sigma} = \sigma^2 \mathbf{J}_{d \times d}
\end{equation}

Since all dimensions track a single underlying spatial process, the individual feature errors are redundant. The $d$-dimensional residual vector collapses to a single scalar random variable $X \sim \mathcal{N}(0, \sigma^2)$ shared across all dimensions:
\begin{equation}
\mathbf{Z} - \bm{\mu}(\theta) = X \mathbf{1}_{d}
\end{equation}
where $\mathbf{1}_{d}$ is a $d \times 1$ column vector of ones.

\noindent
\textbf{Step 3: Derivation of the Over-counting Factor}\\
Evaluating both likelihoods under this singular constraint, projecting $\log L_{\text{true}}(\theta)$ onto its single independent degree of freedom gives:
\begin{equation}
\label{eq:true_singular}
\log L_{\text{true}}(\theta) = -\dfrac{1}{2} \dfrac{X^2}{\sigma^2}
\end{equation}

For the misspecified likelihood $\log L_{\text{mis}}(\theta)$, substituting $Z_i - \mu_i(\theta) = X$ directly into the independent sum gives:
\begin{equation}
\label{eq:mis_singular}
\log L_{\text{mis}}(\theta) = -\dfrac{1}{2} \sum_{i=1}^d \dfrac{X^2}{\sigma^2} = -\dfrac{1}{2} \left( d \cdot \dfrac{X^2}{\sigma^2} \right) = d \cdot \left( -\dfrac{1}{2} \dfrac{X^2}{\sigma^2} \right)
\end{equation}

Substituting Equation~\eqref{eq:true_singular} into Equation~\eqref{eq:mis_singular} gives the exact inflation factor caused by over-counting:
\begin{equation}
\log L_{\text{mis}}(\theta) = d \cdot \log L_{\text{true}}(\theta)
\end{equation}

\noindent
\textbf{Step 4: The Effective Dimension Information Correction}\\
To extend this to highly correlated but non-singular systems, we use the formulation from \cite{bretherton1999effective} to compute the effective number of spatial degrees of freedom ($d_{\text{eff}}$). Let $\mathbf{R}$ be the $d \times d$ empirical correlation matrix computed from the latent training matrix, and let $\lambda_1, \lambda_2, \dots, \lambda_d$ be its eigenvalues. Since the trace of a correlation matrix equals its dimension ($\sum \lambda_i = d$), the effective dimensionality is defined as:
\begin{equation}
d_{\text{eff}} = \dfrac{\left(\sum_{i=1}^d \lambda_i\right)^2}{\sum_{i=1}^d \lambda_i^2} = \dfrac{d^2}{\sum_{i=1}^d \lambda_i^2}
\end{equation}

Because $d_{\text{eff}} \le d$, we recover the true curvature of the likelihood surface by scaling the composite log-likelihood sum by the ratio of effective to nominal dimensions:
\begin{equation}
\log L_{\text{corrected}}(\theta) = \left( \dfrac{d_{\text{eff}}}{d} \right) \cdot \log L_{\text{mis}}(\theta)
\end{equation}

\noindent
\textbf{Step 5: Theoretical Justification via Generalized Bayes}\\
Because the $d=256$ compressed latent features are highly collinear, treating them as independent introduces an information over-counting bias, as the actual number of independent measurements is $d_{\text{eff}} < d$. In an uncorrected MCMC sampler, this inflates the log-likelihood gradients by a factor of $d / d_{\text{eff}}$, lowering the Metropolis-Hastings acceptance rate and producing overly narrow posterior credible intervals.

To address this, we use a Generalized Bayesian Inference framework. Following \cite{ribatet2012bayesian}, Bayesian inference with an unadjusted composite likelihood leads to severe posterior under-coverage. However, applying a magnitude adjustment—scaling the log-pseudolikelihood by a constant given by the ratio of effective to nominal sample size—aligns the curvature of the pseudo-posterior with the true data-generating process. We therefore define a scaling factor $\omega = d_{\text{eff}} / d$ to temper the misspecified independence likelihood. In the generalized updating framework of \cite{bissiri2016general}, $\omega$ acts as a learning rate that weights the composite loss against the prior:
\begin{equation}
\pi(\theta \mid \mathbf{Z^R}) \propto \pi(\theta) \exp\left( \omega \sum_{i=1}^{d} \log p(Z^R_i \mid \theta) \right)
\end{equation}

This adjustment rescales the composite likelihood and appropriately widens the posterior distribution. While the Maximum A Posteriori (MAP) parameter estimates remain unchanged, the generalized posterior produces properly scaled credible intervals, avoiding the artificial certainty of naive independence assumptions and improving the sampling efficiency of the random-walk Metropolis-Hastings algorithm.

\section{Likelihood Formulation under Discrepancy}
\label{app:LikelihoodunderDisc}

\textbf{1. Problem Formulation}\\
To account for structural discrepancies in the physical model, we augment the diagonal Gaussian Process (GP) emulator covariance, $\mathbf{\Sigma}(\boldsymbol{\theta}) \in \mathbb{R}^{d \times d}$, with a dense, low-rank spatial discrepancy covariance. Let $d=256$ denote the latent spatial dimension. We define a fixed basis matrix $\mathbf{K} \in \mathbb{R}^{d \times r}$ containing the top $r=25$ principal components of the empirical latent covariance, and a scalar variance parameter $\kappa$. The total latent state, $\mathbf{Z^R} \sim \mathcal{N}(\bm{\mu}(\boldsymbol{\theta}), \mathbf{\Sigma}^*)$, has the augmented covariance:
\begin{equation}
\mathbf{\Sigma}^* = \mathbf{\Sigma}(\boldsymbol{\theta}) + \kappa \mathbf{K}\mathbf{K}^T
\end{equation}
Directly evaluating the log-likelihood requires the inverse and determinant of the dense $d \times d$ matrix $\mathbf{\Sigma}^*$. At every Markov Chain Monte Carlo (MCMC) step, an $\mathcal{O}(d^3)$ inversion is computationally prohibitive. Because the rank of the discrepancy matrix is small ($r \ll d$), we use the Woodbury Matrix Identity and the Matrix Determinant Lemma to reduce the computational complexity to $\mathcal{O}(r^3)$.

\noindent
\textbf{2. Inverse via Woodbury Matrix Identity}\\
The Sherman–Morrison–Woodbury formula \citep{sherman1949adjustment,sherman1950adjustment,woodbury1950inverting} states that for conformable matrices $\mathbf{A, U, C, V}$:
\begin{equation}
\label{eq:woodbury}
(\mathbf{A} + \mathbf{UCV})^{-1} = \mathbf{A}^{-1} - \mathbf{A}^{-1}\mathbf{U}(\mathbf{C}^{-1} + \mathbf{VA}^{-1}\mathbf{U})^{-1}\mathbf{VA}^{-1}
\end{equation}
We assign our components as follows:
\begin{itemize}
    \item $\mathbf{A} = \mathbf{\Sigma}(\boldsymbol{\theta})$, a $d \times d$ diagonal matrix where $\mathbf{A}^{-1} = \text{diag}(1/\sigma_1^2, \dots, 1/\sigma_d^2)$.
    \item $\mathbf{U} = \mathbf{K}$, the $d \times r$ basis matrix.
    \item $\mathbf{C} = \kappa \mathbf{I}_r$, an $r \times r$ scaled identity matrix.
    \item $\mathbf{V} = \mathbf{K}^T$, the $r \times d$ transposed basis matrix.
\end{itemize}
Substituting these matrices into Equation~\eqref{eq:woodbury} gives the exact analytical inverse of the augmented covariance:
\begin{equation}
\label{eq:sigma_inv}
{\mathbf{\Sigma}^*}^{-1} = \mathbf{\Sigma}^{-1} - \mathbf{\Sigma}^{-1}\mathbf{K} \left[ \dfrac{1}{\kappa}\mathbf{I}_r + \mathbf{K}^T \mathbf{\Sigma}^{-1} \mathbf{K} \right]^{-1} \mathbf{K}^T \mathbf{\Sigma}^{-1}
\end{equation}
The only matrix inversion required here is for the bracketed inner matrix, which is of size $r \times r$.

\noindent
\textbf{3. Log-Determinant via Matrix Determinant Lemma}\\
To evaluate the likelihood penalty term, we need to compute $\log |\mathbf{\Sigma}^*|$. The Generalized Matrix Determinant Lemma \citep{sylvester1851xxxvii,woodbury1950inverting} states:
\begin{equation}
\label{eq:det_lemma}
|\mathbf{A} + \mathbf{UCV}| = |\mathbf{A}| \cdot |\mathbf{C}| \cdot |\mathbf{C}^{-1} + \mathbf{VA}^{-1}\mathbf{U}|
\end{equation}
Applying our assigned matrices, the determinants of the individual parts are:
\begin{itemize}
    \item $|\mathbf{A}| = \prod_{i=1}^d \sigma_i^2$
    \item $|\mathbf{C}| = |\kappa \mathbf{I}_r| = \kappa^r$
    \item The inner matrix is $\left( \dfrac{1}{\kappa}\mathbf{I}_r + \mathbf{K}^T \mathbf{\Sigma}^{-1} \mathbf{K} \right)$
\end{itemize}
Taking the natural logarithm of Equation~\eqref{eq:det_lemma} gives the log-determinant:
\begin{equation}
\log |\mathbf{\Sigma}^*| = \sum_{i=1}^d \log(\sigma_i^2) + r \log \kappa + \log \left| \dfrac{1}{\kappa}\mathbf{I}_r + \mathbf{K}^T \mathbf{\Sigma}^{-1} \mathbf{K} \right|
\end{equation}

\noindent
\textbf{4. Algorithmic Implementation and the Exponent Term}\\
Let $\mathbf{v}_{\text{res}} = \mathbf{Z^R} - \bm{\mu}(\boldsymbol{\theta})$ be the residual vector. To compute the Mahalanobis distance exponent $( \mathbf{v}_{\text{res}}^T {\mathbf{\Sigma}^*}^{-1} \mathbf{v}_{\text{res}} )$, we arrange the operations to take advantage of vectorization and avoid dense matrix-matrix multiplications. We define the $r \times r$ inner matrix:
\begin{equation}
\mathbf{M}_{\text{inner}} = \dfrac{1}{\kappa}\mathbf{I}_r + \mathbf{K}^T \mathbf{\Sigma}^{-1} \mathbf{K}
\end{equation}
We then compute the baseline scaled residual vector:
\begin{equation}
\mathbf{t}_1 = \mathbf{\Sigma}^{-1} \mathbf{v}_{\text{res}}
\end{equation}
Substituting $\mathbf{M}_{\text{inner}}$ and $\mathbf{t}_1$ into the right-hand side of the Woodbury identity (Equation~\eqref{eq:sigma_inv}) gives the partial exponent vector:
\begin{equation}
{\mathbf{\Sigma}^*}^{-1} \mathbf{v}_{\text{res}} = \mathbf{t}_1 - \mathbf{\Sigma}^{-1} \mathbf{K} \left( \mathbf{M}_{\text{inner}}^{-1} (\mathbf{K}^T \mathbf{t}_1) \right)
\end{equation}
The final quadratic exponent is the dot product of the raw residual and this partial exponent:
\begin{equation}
\text{Exponent} = \mathbf{v}_{\text{res}}^T \left( {\mathbf{\Sigma}^*}^{-1} \mathbf{v}_{\text{res}} \right)
\end{equation}

\noindent
\textbf{5. Final Information-Corrected Likelihood}\\
Combining the log-determinant and the quadratic exponent gives the log-likelihood. To account for the multicollinearity of the compressed latent space, we apply the effective dimensionality scaling factor $\omega = d_{\text{eff}} / d$ derived in Appendix \textcolor{red}{A}. The complete log-likelihood evaluated at each MCMC step is:
\begin{equation}
\log \mathcal{L}(\boldsymbol{\theta}, \kappa \mid \mathbf{Z^R}) = - \dfrac{1}{2} \left( \log |\mathbf{\Sigma}^*| + \text{Exponent} + d \log(2\pi) \right) \times \left( \dfrac{d_{\text{eff}}}{d} \right)
\end{equation}
This formulation scales easily to millions of evaluations, allowing us to calibrate both the physical parameters $\boldsymbol{\theta}$ and the discrepancy variance $\kappa$.

\section{Comparison with Simulation based inference}
\label{app:sbi}

Simulation-Based Inference (SBI) is a likelihood-free framework for approximating Bayesian posterior distributions when analytical likelihoods are intractable. Within the broader SBI paradigm, Neural Posterior Estimation (NPE) is one of the most prominent approaches. Rather than estimating the likelihood function, NPE trains a neural density estimator directly on parameter-output pairs generated by a forward simulator, learning a direct mapping from the model outputs to the posterior distribution over parameters. Once trained, this network is evaluated on the real observations to obtain the approximate posterior, bypassing explicit likelihood evaluations altogether. However, neural SBI methods like NPE frequently fail or produce heavily biased, overconfident posteriors in data-poor situations where the simulation budget or sample size is severely constrained \citep{delaunoy2024low, wang2024comprehensive, alvey2026simulation}.

\begin{figure}[t!]
  \centering
  \begin{subfigure}[b]{0.485\textwidth}
    \includegraphics[width=1\textwidth]{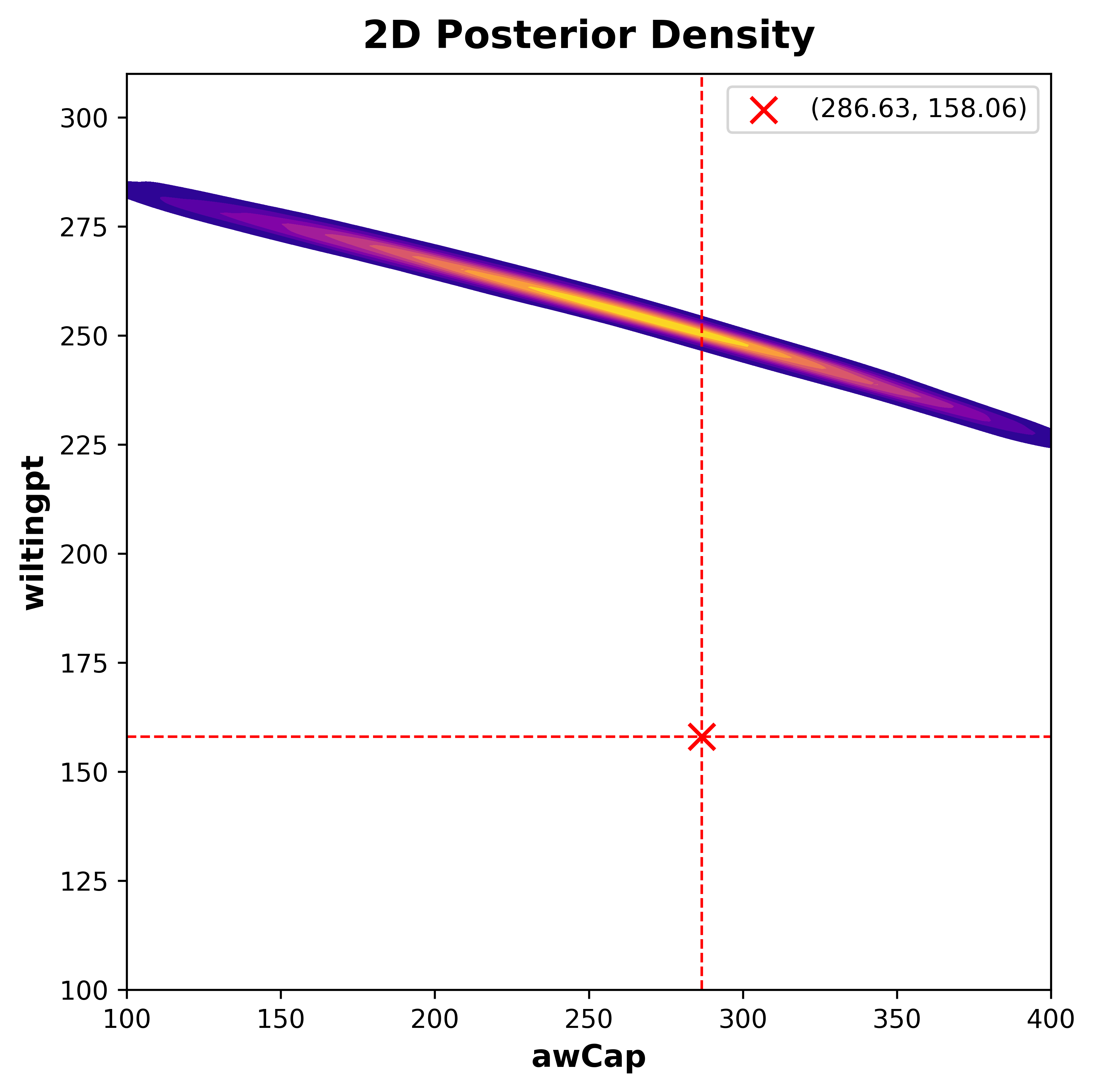}
    \caption{}
    \label{fig:2Dposterior_sbi}
  \end{subfigure}
  \hspace{0.1cm}
  \begin{subfigure}[b]{0.485\textwidth}
    \includegraphics[width=1\textwidth]{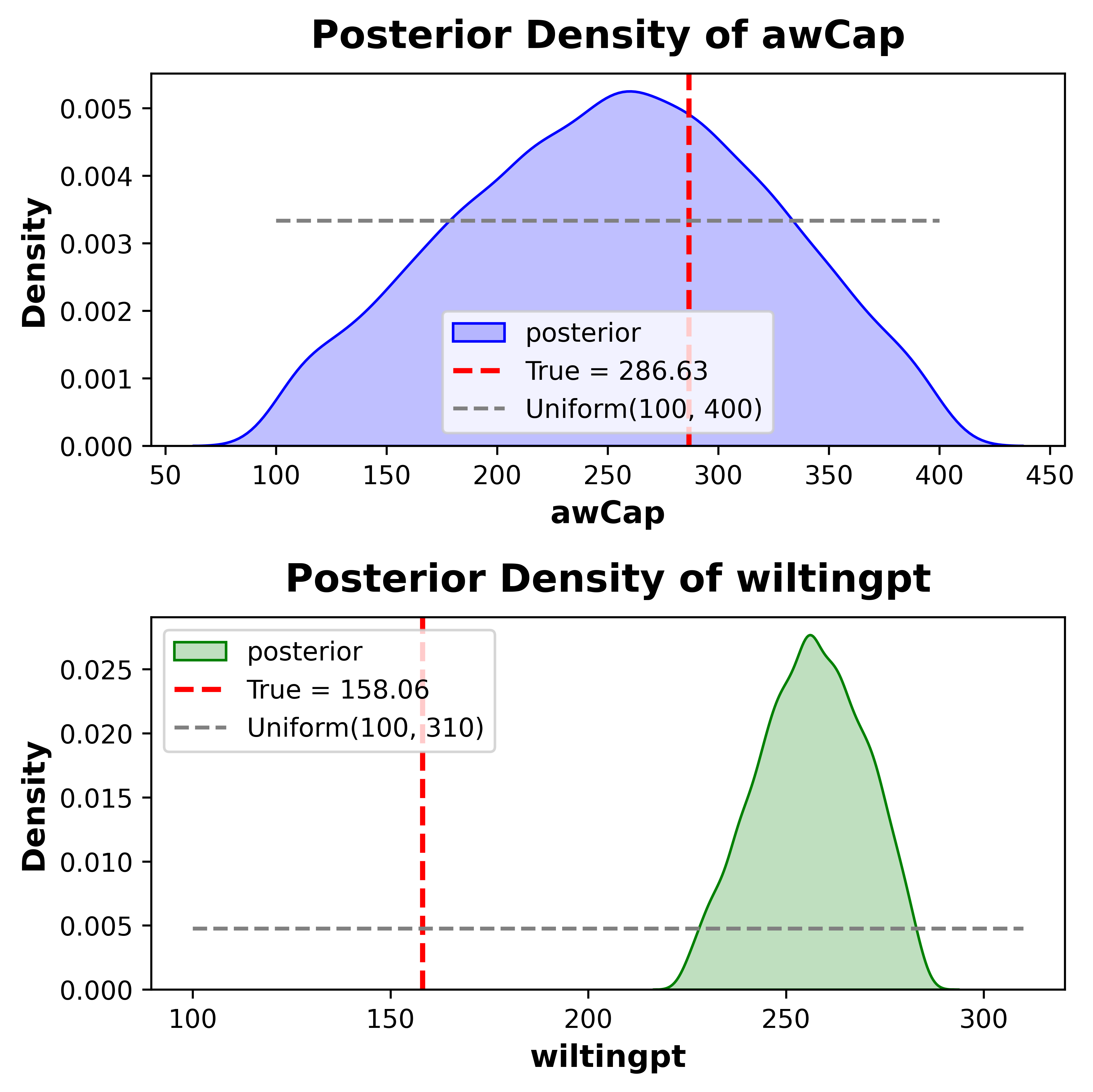}
    \caption{}
    \label{fig:1Dposterior_sbi}
  \end{subfigure}
  \caption{Posterior density obtained via simulation-based inference. (a) 2-dimensional KDE plot for the joint posterior distribution, (b) 1-dimensional KDE plots for the marginal posteriors. The disparity demonstrates the method's inability to yield a reliable posterior under a strictly constrained simulation budget.}
  \label{fig:Sbi_post}
\end{figure}

To evaluate this limitation directly, we ran an NPE experiment using the \texttt{sbi} package in Python that dynamically queries the simulator rather than relying on a predefined training ensemble. For the testing situation, we used a model output as the data for calibration, leaving with an advantage of actually knowing the ground truth to compare the results with. We operated under the same strict computational budget of only $200$ model evaluations, ran the full inference procedure and drew $5,000$ samples from the resulting posterior distribution. Figure~\ref{fig:Sbi_post} shows the posterior density estimated via this SBI approach. While the inference procedure itself is computationally fast, the severely biased posterior illustrates how NPE breaks down under a restricted evaluation budget. The posteriors clearly failed to capture the truth. Consequently, SBI produces physically implausible results, whereas our CAE-LSTM-GP framework remains squarely within the domain of physical plausibility. We have also verified this result by considering more number of training samples, almost in the order of thousands. Even in such cases NPE produced posteriors that lack physical meaning and failed to represent the truth.

\section{MCMC Diagnostics}
\label{app:MCMCDiag}

\begin{figure}[t!]
  \centering
    \includegraphics[width=0.8\textwidth]{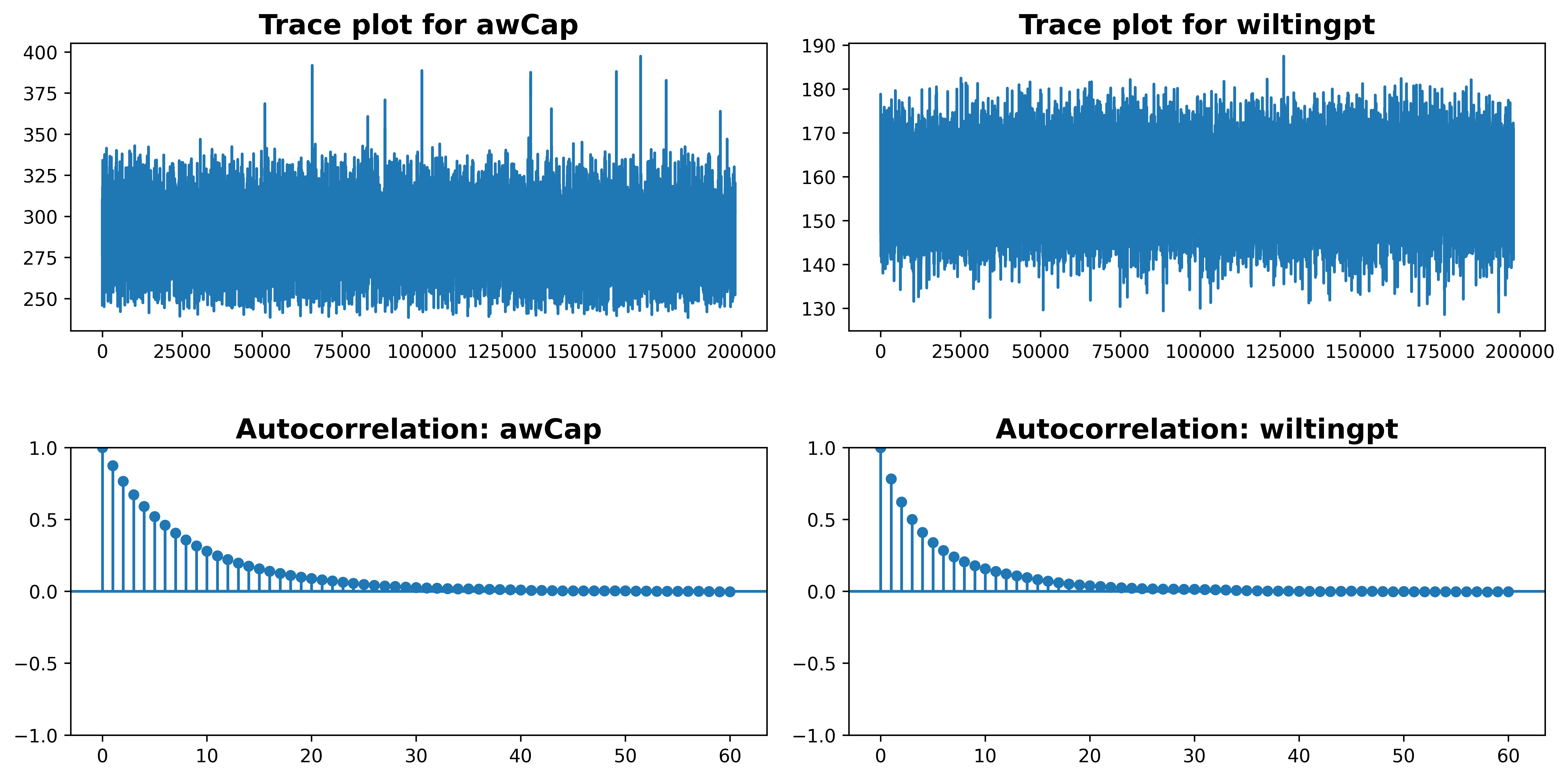}
    \caption{Diagnostic traceplots and autocorrelation plots for Perfect Model Experiment with no discrepancy model.}
  \label{fig:Diag_nodisc}
\end{figure}

\begin{figure}[t!]
  \centering
    \includegraphics[width=0.8\textwidth]{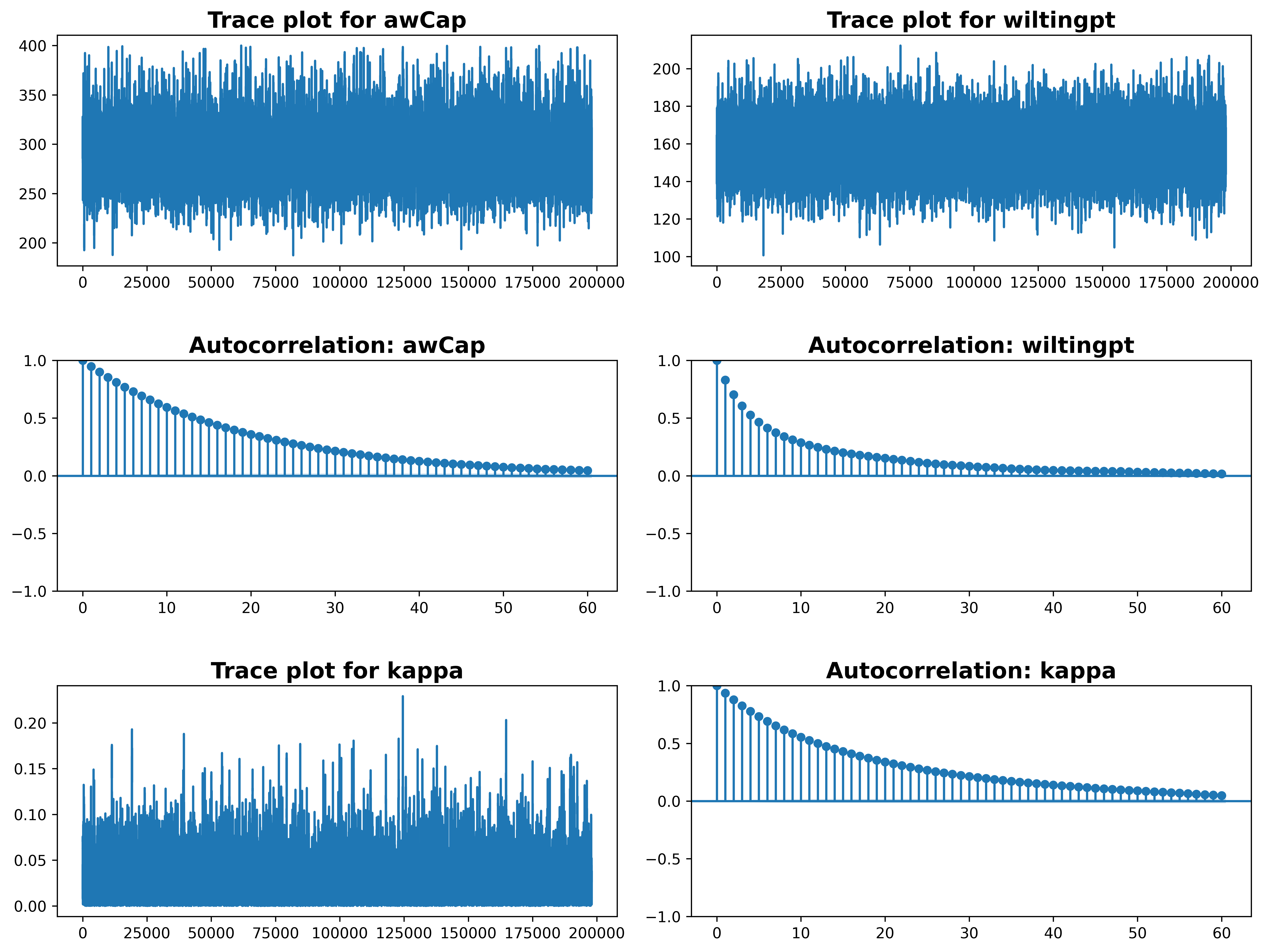}
    \caption{Diagnostic traceplots and autocorrelation plots for Perfect Model Experiment with manual discrepancy model.}
  \label{fig:Diag_manualdisc}
\end{figure}

\begin{figure}[t!]
  \centering
    \includegraphics[width=0.8\textwidth]{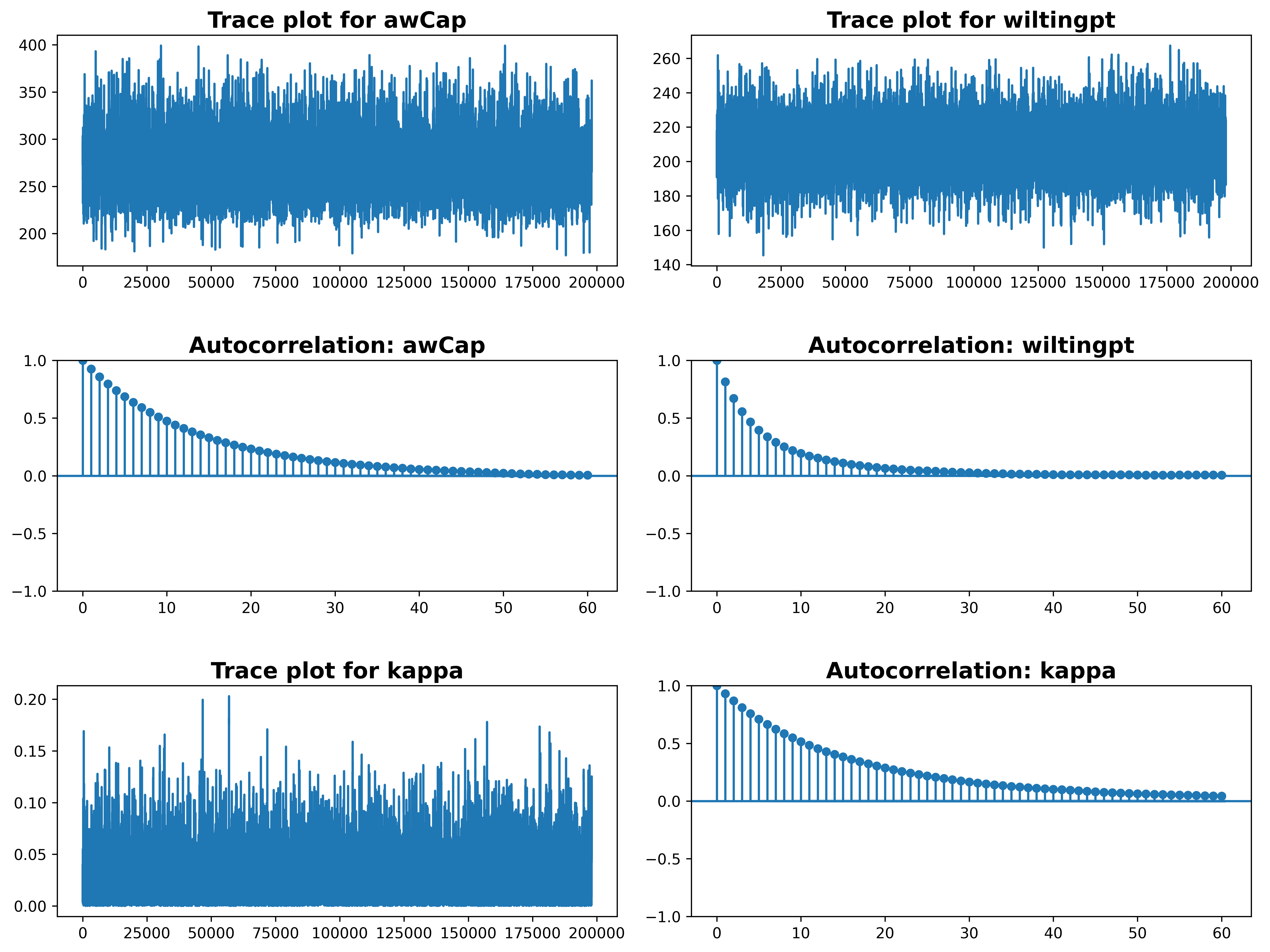}
    \caption{Diagnostic traceplots and autocorrelation plots for real data based calibration.}
  \label{fig:Diag_data}
\end{figure}

The MCMC diagnostics for the Bayesian calibration scenarios detailed in Sections \textcolor{red}{5} and \textcolor{red}{6} of the main paper are presented here. Convergence is assessed via trace plots, while chain dependence is evaluated using autocorrelation plots. Across all cases, the diagnostics indicate valid posterior samplimg. Figure~\ref{fig:Diag_nodisc} displays the diagnostics for the discrepancy-free calibration (Section \textcolor{red}{5.1} in the paper), which infers only the two physical model parameters. Figure~\ref{fig:Diag_manualdisc} presents the synthetic discrepancy scenario (Section \textcolor{red}{5.2} in the paper), and Figure~\ref{fig:Diag_data} covers the real-world SMAP data calibration (Section \textcolor{red}{6} in the paper). Both of these latter scenarios include the discrepancy variance parameter $\kappa$ in addition to the physical model parameters.

\section{Posterior Predictive Checks}
\label{app:ppd}

\begin{figure}[t!]
    \centering
    \begin{subfigure}[b]{\textwidth}
        \centering
        \includegraphics[width=0.85\textwidth]{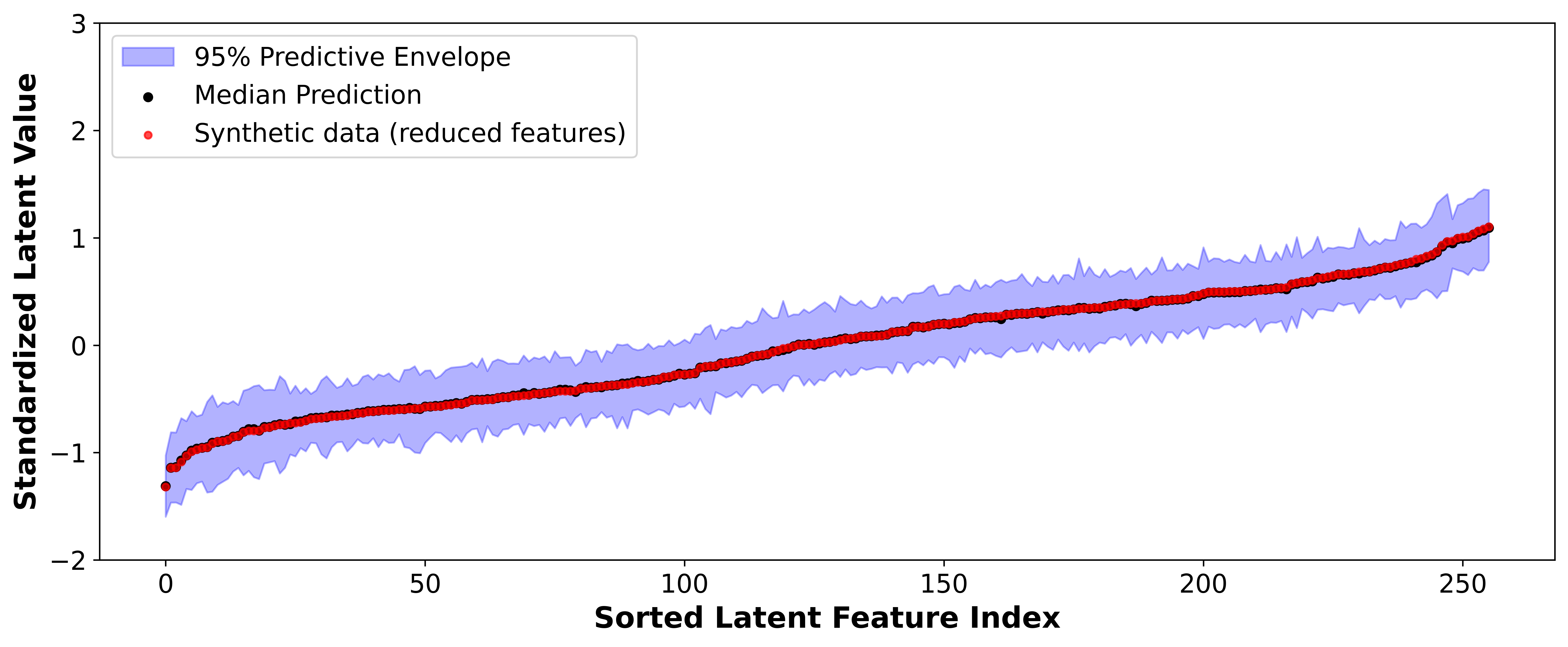}
        \caption{}
        \label{fig:PPD_nodisc}
    \end{subfigure}
    
    \vspace{0.3cm}
    
    \begin{subfigure}[b]{\textwidth}
        \centering
        \includegraphics[width=0.85\textwidth]{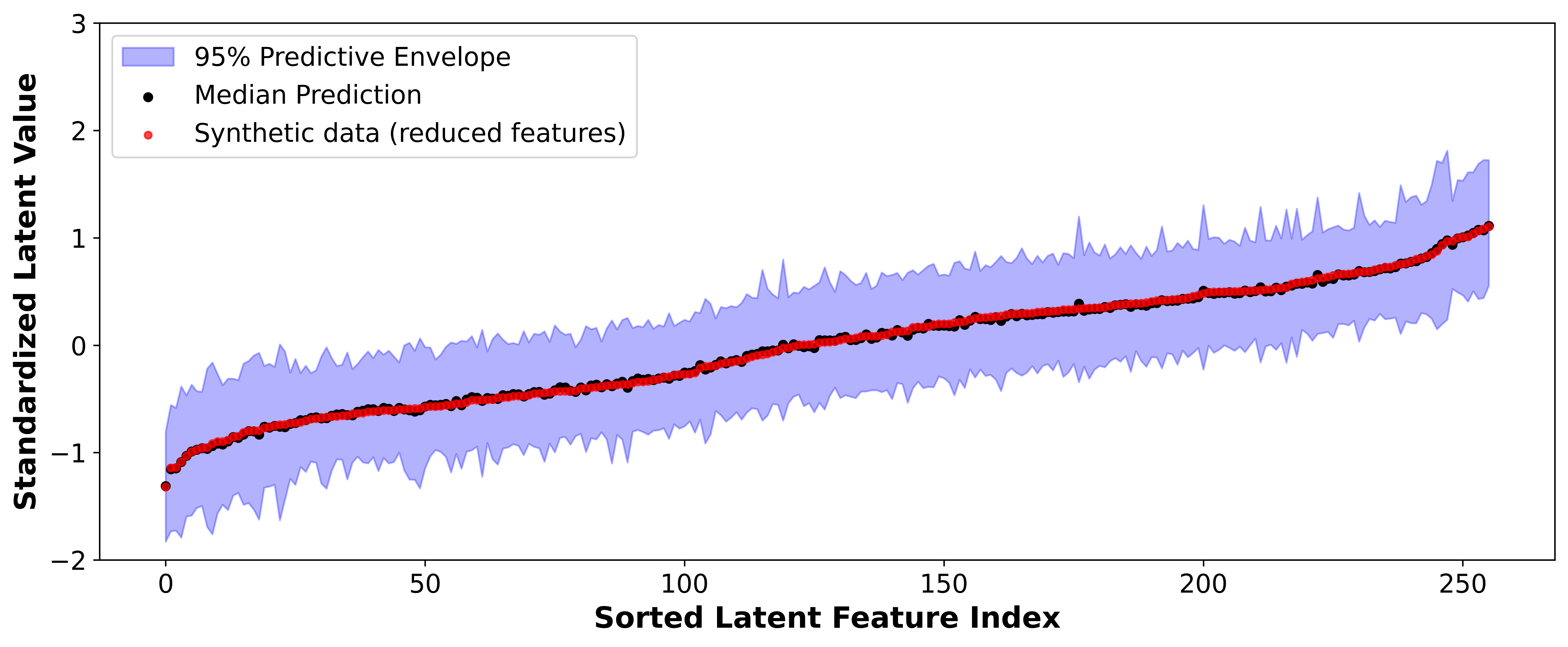}
        \caption{}
        \label{fig:PPD_manualdisc}
    \end{subfigure}
    
    \vspace{0.3cm}
    
    \begin{subfigure}[b]{\textwidth}
        \centering
        \includegraphics[width=0.85\textwidth]{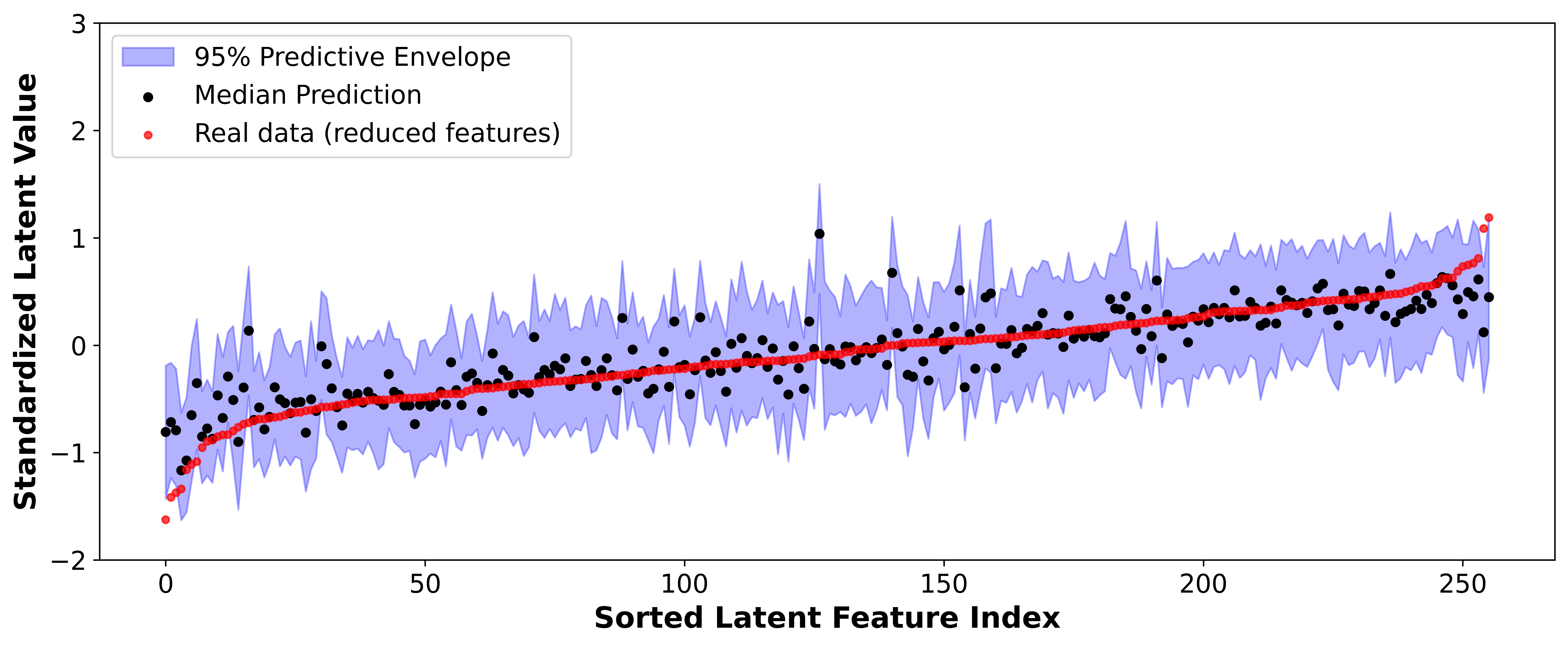}
        \caption{}
        \label{fig:PPD_realdata}
    \end{subfigure}
    
    \caption{Posterior predictive checks in the latent space for (a) the simulated experiment without discrepancy, (b) the simulated experiment with manual bias, and (c) the standard calibration using empirical SMAP data. The latent features-both median prediction and the data-have been sorted in ascending order to facilitate visualization.}
    \label{fig:PPD_Checks}
\end{figure}

To validate the Bayesian calibration process, we perform posterior predictive checks. For each calibration scenario, we thin the posterior chains to retain approximately $4000$--$5000$ nearly independent samples. We propagate these parameter vectors through the reduced-dimensional GP emulator to generate predictive distributions, evaluating whether the target data falls within the $95\%$ pointwise posterior predictive intervals as well as its distance from the median prediction. In the synthetic experiments, the target data consists of a withheld model simulation, as explained previously. As illustrated in Figure~\ref{fig:PPD_Checks}, we have sorted the values of the latent layer in ascending order. The values themselves may have complex interpretations since they are products of neural networks, but our aim here is to check the overall calibration performance. The framework successfully captures the target features for the simulated scenarios. When applied to the empirical SMAP dataset, the predictive coverage remains valuable, with only around $4\%$ of the latent features falling outside the $95\%$ predictive envelope.

\end{appendix}

\baselineskip=14pt
\bibliographystyle{apalike}

\bibliography{ref}